\RequirePackage{fix-cm}
\documentclass[11pt]{article}
\usepackage[skip=5.5pt]{parskip}
\usepackage[utf8]{inputenc}
\usepackage{amsmath, amssymb, amsthm}
\usepackage{mathtools}
\usepackage{booktabs}
\usepackage{float}
\usepackage{physics}
\usepackage{enumitem}
\usepackage[left=2.5cm,right=2.5cm,top=3cm,bottom=3cm]{geometry}
\usepackage{xcolor}
\usepackage{dsfont}
\usepackage{authblk}
\usepackage{pifont}
\usepackage[colorlinks=true,linkcolor=myblue,citecolor=myblue,urlcolor=myblue]{hyperref}
\usepackage{longtable}

\usepackage{libertinus}
\usepackage[T1]{fontenc}

\usepackage{tikz}
\usetikzlibrary{backgrounds,positioning,shapes.geometric,decorations.markings,arrows,knots,calc,decorations.pathmorphing,decorations.pathreplacing,calligraphy,calc,shapes,fit,fadings}
\tikzset{snake it/.style={
    decorate,
    decoration={snake,amplitude=0.07cm,post=lineto, post length=0.2cm},
}}
\tikzset{green_box/.style={
    very thick,
    text=mygreen!40!black,
    draw=mygreen!80!white,
    rounded corners,
    minimum height=1.1cm,
    minimum width=1.1cm,
    fill=mygreen!30,
}}
\tikzset{blue_box/.style={
    very thick,
    text=myblue!40!black,
    draw=myblue!80!white,
    rounded corners,
    minimum height=1.1cm,
    minimum width=1.1cm,
    fill=myblue!30,
}}

\definecolor{LightGray}{RGB}{220,220,220}
\definecolor{myred}{RGB}{255, 19, 0}
\definecolor{myblue}{RGB}{14, 81, 167}
\definecolor{myorange}{RGB}{255, 129, 0}
\definecolor{mygreen}{RGB}{0, 146, 44}
\definecolor{mypurple}{HTML}{9f53e0}
\definecolor{boxcolor}{HTML}{f1f1ff}
\definecolor{myyellow}{HTML}{ffd000}

\usepackage{tcolorbox}
\theoremstyle{definition}
\tcbuselibrary{breakable,skins}

\newtheorem{lemma}{Lemma}[section]
\tcolorboxenvironment{lemma}{
    boxrule=0pt,
    colback=myblue!4!white,
    borderline west={2.5pt}{0pt}{myblue!80!white},
    frame hidden,
    sharp corners,
    enhanced,
}

\tcolorboxenvironment{lemmaBreakable}{
    boxrule=0pt,
    colback=myblue!4!white,
    borderline west={2.5pt}{0pt}{myblue!80!white},
    frame hidden,
    sharp corners,
    enhanced,
    breakable,
}
\newtheorem{appendixLemma}{Lemma}[section]
\tcolorboxenvironment{appendixLemma}{
    boxrule=0pt,
    colback=myblue!4!white,
    borderline west={2.5pt}{0pt}{myblue!80!white},
    frame hidden,
    sharp corners,
    enhanced,
    breakable,
}

\tcolorboxenvironment{proposition}{
    boxrule=0pt,
    colback=myblue!3!white,
    borderline west={2.5pt}{0pt}{myblue!80!white},
    frame hidden,
    sharp corners,
    enhanced,
}

\newtheorem{fact}[lemma]{Fact}
\tcolorboxenvironment{fact}{
    boxrule=0pt,
    colback=myblue!3!white,
    borderline west={2.5pt}{0pt}{myblue!80!white},
    frame hidden,
    sharp corners,
    enhanced,
}

\newtheorem{theorem}[lemma]{Theorem}
\tcolorboxenvironment{theorem}{
    boxrule=0pt,
    colback=myyellow!3!white,
    borderline west={2.5pt}{0pt}{myyellow},
    frame hidden,
    sharp corners,
    enhanced,
}

\newtheorem{corollary}[lemma]{Corollary}
\tcolorboxenvironment{corollary}{
    boxrule=0pt,
    colback=myblue!4!white,
    borderline west={2.5pt}{0pt}{myblue!80!white},
    frame hidden,
    sharp corners,
    enhanced,
}

\theoremstyle{definition}

\newtheorem{definition}[lemma]{Definition}
\tcolorboxenvironment{definition}{
    boxrule=0pt,
    colback=mygreen!4!white,
    borderline west={2.5pt}{0pt}{mygreen},
    frame hidden,
    sharp corners,
    enhanced,
}

\newtheorem{remark}[lemma]{Remark}
\tcolorboxenvironment{remark}{
    boxrule=0pt,
    colback=black!3!white,
    borderline west={2.5pt}{0pt}{black!65!white},
    frame hidden,
    sharp corners,
    parbox=false,
    enhanced,
    breakable,
}

\tcolorboxenvironment{example}{
    boxrule=0pt,
    colback=black!3!white,
    borderline west={2.5pt}{0pt}{black!65!white},
    frame hidden,
    sharp corners,
    parbox=false,
    enhanced,
    breakable,
}

\newtheorem*{result}{Result}
\tcolorboxenvironment{result}{
    boxrule=0pt,
    colback=myblue!4!white,
    borderline west={2.5pt}{0pt}{myblue!80!white},
    frame hidden,
    sharp corners,
    enhanced,
}

\newtcolorbox{protocolbox}[2][]{%
  colback=gray!5,
  colframe=black!75,
  fonttitle=\bfseries,
  title={Protocol: #2},
  sharp corners,
  boxrule=0.8pt,
  segmentation style={solid},
  breakable,
  #1
}

\hypersetup{
    colorlinks,
    linkcolor={myblue},
    citecolor={myblue},
    urlcolor={myblue},
}

\newcommand{\1}{\mathds{1}}
\newcommand{\cb}{\mathrm{cb}}
\newcommand{\Hup}{H^{\uparrow}}
\newcommand{\cA}{\mathcal{A}}
\newcommand{\cB}{\mathcal{B}}
\newcommand{\cC}{\mathcal{C}}
\newcommand{\cD}{\mathcal{D}}
\newcommand{\cF}{\mathcal{F}}
\newcommand{\cM}{\mathcal{M}}
\newcommand{\cK}{\mathcal{K}}
\newcommand{\cN}{\mathcal{N}}
\newcommand{\cV}{\mathcal{V}}
\newcommand{\cQ}{\mathcal{Q}}
\newcommand{\cP}{\mathcal{P}}

\newcommand{\cE}{\mathcal{E}}
\newcommand{\cT}{\mathcal{T}}
\newcommand{\cI}{\mathcal{I}}
\newcommand{\cU}{\mathcal{U}}
\newcommand{\cX}{\mathcal{X}}
\newcommand{\cY}{\mathcal{Y}}
\newcommand{\cZ}{\mathcal{Z}}
\newcommand{\bA}{\bar{A}}
\newcommand{\bB}{\bar{B}}
\newcommand{\ones}{\mathbf{1}}

\newcommand{\Max}[1]{\mathrm{Max}(#1)}
\newcommand{\Min}[1]{\mathrm{Min}(#1)}

\hypersetup{
    colorlinks,
    linkcolor=myblue,
    citecolor=myblue,
    filecolor=myblue,
    urlcolor=myblue,
    pdftitle={Device-independent quantum key distribution secure against memory effects},
    pdfauthor={Martin Sandfuchs and Renato Renner},
}

\title{\vspace{-2cm} Device-independent quantum key distribution secure against memory effects}
\author[$*$]{Martin Sandfuchs}
\author[$*$]{Renato Renner}

\affil[$*$]{Institute for Theoretical Physics, ETH Zurich, Zurich, Switzerland}
\date{December 28, 2026}

\begin{document}
\maketitle
\begin{abstract}
    Device memory poses significant challenges to the security of device-independent quantum key distribution (DI-QKD) protocols. Existing techniques, such as the entropy accumulation theorem (EAT), only work if the public announcements in a given round reveal little or nothing about prior rounds. When this condition fails, protocols which are secure against collective attacks can become insecure. To overcome this limitation, we introduce an additional sampling step where the protocol rounds are split into blocks and only one round of each block is kept. We show that this sampling procedure allows for an EAT which works without needing any Markov-chain assumption. The price is a reduction of the asymptotic key rate. We apply this technique to the DI-QKD protocol with random post-selection to show that DI-QKD is possible at a detection efficiency of $\eta \approx 68.5\%$. Our proof is based on multi-index Schatten norms and may be of independent interest.
\end{abstract}

\section{Introduction}
Most of what we can prove about a repeated experiment rests on the assumption that the repetitions are independent. While in many experimental settings this independence can be justified physically \cite{Renner_2007}, in cryptography the assumption is not ours to make since the adversary is free to correlate the rounds of the protocol. As a result, security can only be shown for quantum key distribution (QKD) protocols which do not allow the adversary to exploit correlations between the rounds. For instance, in the entropy accumulation theorem (EAT) this is captured by the Markov-chain and non-signalling conditions \cite{Dupuis_2020,Metger_2022}. Unfortunately, these conditions are particularly restrictive in the device-independent (DI) setting where the adversary is allowed to manipulate the quantum devices arbitrarily \cite{Ekert_1991,Pironio_2009,Arnon_Friedman_2019}. In particular, the devices may have memory which can introduce strong correlations. DI-QKD protocols therefore need to be carefully designed, or risk becoming insecure \cite{Barrett_2013,Thinh_2016,Tan_2023,Sandfuchs_2023}.
One prominent example of the impact of memory on DI-QKD is the protocol with random post-selection \cite{Xu_2022, Liu_2022}. While the protocol achieves an impressive noise threshold against collective attacks, its security is compromised when general attacks with device memory are allowed~\cite{Sandfuchs_2023}.

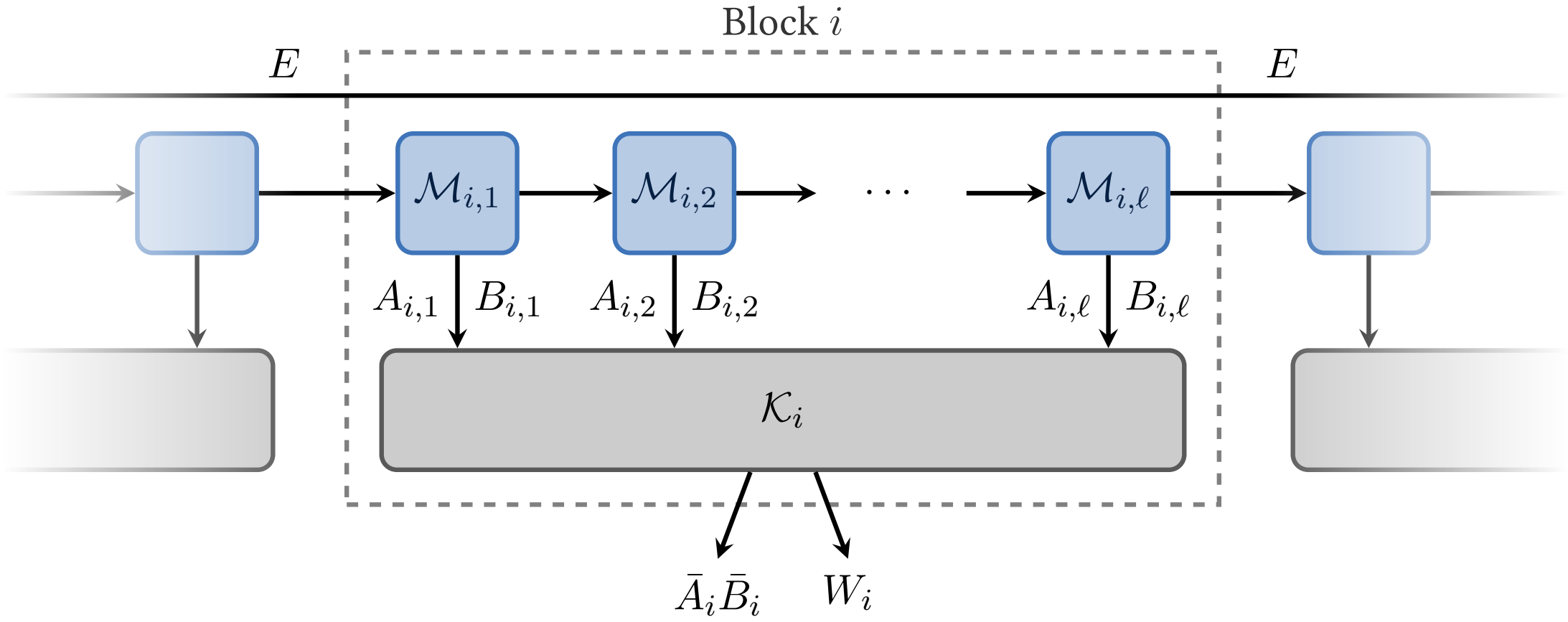
\begin{figure}[ht!]
    \centering
    \begin{tikzpicture}
        \node[blue_box] (M1) at (0, 0) {$\cM_{i,1}$};
        \node[blue_box] (M2) at (2, 0) {$\cM_{i,2}$};

        \node (dots) at (4, 0) {$\cdots$};
        \node[blue_box] (Ml) at (6, 0) {$\cM_{i,\ell}$};

        \node[blue_box] (prev) at (-2.4, 0) {\phantom{$\cM_{i,\ell}$}};
        \node[blue_box] (next) at (8.4, 0) {\phantom{$\cM_{i,1}$}};
        \draw[very thick, ->, >=stealth] (-4.8,0) -- (prev.west);
        \draw[very thick, ->, >=stealth] (prev.east) -- (M1.west);
        \draw[very thick, ->, >=stealth] (M1.east) -- (M2.west);
        \draw[very thick, ->, >=stealth] (M2.east) -- ([xshift=-0.3cm] dots.west);
        \draw[very thick, ->, >=stealth] ([xshift=+0.3cm] dots.east) -- (Ml.west);
        \draw[very thick, ->, >=stealth] (Ml.east) -- (next.west);
        \draw[very thick, ->, >=stealth] (next.east) -- (10.8,0);

        \node[blue_box, fit=(M1.west) (Ml.east), yshift=-2.0cm, fill=black!20!white, draw=black!65!white] (K) {};
        \node[align=center] at (K.center) {$\cK_i$};
        \draw[very thick, ->, >=stealth] (M1.south) -- node[left]{$A_{i,1}$} node[right]{$B_{i,1}$} (M1.south |- K.north);
        \draw[very thick, ->, >=stealth] (M2.south) -- node[left]{$A_{i,2}$} node[right]{$B_{i,2}$} (M2.south |- K.north);
        \draw[very thick, ->, >=stealth] (Ml.south) -- node[left]{$A_{i,\ell}$}  node[right]{$B_{i,\ell}$} (Ml.south |- K.north);
        \draw[very thick, ->, >=stealth] ([xshift=-0.3cm] K.south) -- ([xshift=-0.6cm,yshift=-0.8cm] K.south) node[below]{$\bar{A}_i \bar{B}_i$};
        \draw[very thick, ->, >=stealth] ([xshift=+0.3cm] K.south) -- ([xshift=+0.6cm, yshift=-0.8cm,] K.south) node[below]{$W_i$};

        \foreach \roundnode/\edge in {prev/-4.6,next/10.6}{
            \node[blue_box, fit={(\roundnode.west) (\roundnode.east) (\edge,0)},
                  yshift=-2cm, fill=black!20, draw=black!65] (neighbor) {};
            \draw[very thick, ->, >=stealth] (\roundnode.south)
                -- (\roundnode.south |- neighbor.north);
        }
        \draw[very thick, ->, >=stealth] (-4.8,0.9) -- (10.8,0.9);
        \node at (-1.6, 1.2) {$E$};
        \node at (7.6, 1.2) {$E$};

        \fill[white, path fading=east, fading transform={xscale=0.66}]
            (-4.9,-2.7) rectangle (-0.8,1.1);
        \fill[white, path fading=west, fading transform={xscale=0.66}]
            (6.8,-2.7) rectangle (10.9,1.1);

        \begin{scope}[on background layer]
            \node[fit={(K) (M1) (Ml) (3, 1.0)}, inner xsep=3mm, inner ysep=3mm,
                  draw=gray, very thick, dashed, rounded corners=0pt] (block) {};
        \end{scope}
        \node[above, text=black!80] at (block.north) {Block $i$};
    \end{tikzpicture}
        
    \caption{
        The sampling procedure. The $n = k \ell$ rounds are split into $k$ blocks of $\ell$ rounds each. The blocks are labelled $i = 1, \ldots, k$ and the rounds within a block are labelled $j = 1, \ldots, \ell$. Each channel $\cM_{i,j}$ outputs a secret raw-key register $A_{i,j}$ and a public side information register $B_{i,j}$. The channel $\cK_i$ samples $W_i \in \{1, \ldots, \ell\}$ uniformly at random and outputs $\bar{A}_i = A_{i,W_i}$ and $\bar{B}_i = B_{i,W_i}$. It also outputs the register~$W_i$.
    }
    \label{fig:post_selection}
\end{figure}

In this paper we provide a generic method to deal with memory effects in DI-QKD protocols\footnote{We consider memory between the rounds of a single run of the protocol. The reuse of devices in several runs \cite{Barrett_2013} is a different issue.} (see Section~\ref{sec:protocol} for the protocol definition). In particular, we show that practically all relevant DI-QKD protocols which are secure against collective attacks can be modified to remain secure against general attacks (at the cost of a reduced key rate, see Corollary~\ref{cor:asymptotic_rate}).
To illustrate the main idea, let us consider the attack in~\cite{Sandfuchs_2023}. The main observation in \cite{Sandfuchs_2023} was that if the public announcements depend on the device's measurement results, then the adversary can use the announcements to reveal information about prior secret bits. More precisely, by correlating the outcomes of different rounds, the public announcements provide the adversary with a noisy channel through which she can (partially) leak the value of prior secret bits. To circumvent this type of attack, we introduce an additional sampling step on top of the original protocol. More concretely, we split the protocol rounds into $k$ blocks of $\ell$ rounds each. From every block, only a single round is kept while all the others are discarded (see Figure~\ref{fig:post_selection}). The intuition is that if in block $i$ the adversary tries to leak information about a bit from a previous block $i' < i$, then this only works if the correct rounds in blocks $i$ and $i'$ are kept. Since this happens with probability $1/\ell^2$ we expect that the leakage is also  suppressed by a factor of $1/\ell^2$. In contrast, the entropy contributed by the sampled registers will only be suppressed by the sifting factor $1/\ell$.\footnote{This is reminiscent of prior work on min-entropy sampling \cite{Koenig_2011,Wullschleger_2014,Dupuis_2015}. The main difference is that \cite{Koenig_2011,Wullschleger_2014,Dupuis_2015} do not have the side information registers $B_{i,j}$ and we assume a per-round entropy condition (see \eqref{eq:ent_condition}) instead of a global entropy condition.} Hence, by increasing $\ell$, the honest parties can arbitrarily suppress the rate of leaked information.

\paragraph{Main results.} Our first main result is that, after sampling, the Rényi entropy has a leakage term which is suppressed by a factor $1/\ell^2$. This confirms our intuition from above. In particular we have:
\begin{result}[{Theorem~\ref{thm:renyi_sampling}, simplified}]
    Assume that for all $i, j$
    \begin{equation} \label{eq:ent_condition}
        \inf_{\omega} \Hup_{\alpha}(A_{i,j}|B_{i,j} F)_{\cM_{i,j}[\omega]} \geq h,
    \end{equation}
    where $F$ is a register purifying the channel input. Then for any $\alpha > 1$
    \begin{equation*}
        \Hup_{\alpha}(\bar{A}^k|\bar{B}^k W^k E) \geq k\ell \left[ \frac{1}{\ell} h - \frac{2}{\ell^2} \log |\cB| \right] - \mathcal{O}(k(\alpha - 1)),
    \end{equation*}
    where $|\cB|$ denotes the dimension of the $B_{i,j}$ registers.
\end{result}
In particular, by choosing $\ell = \frac{4 \log |\cB|}{h}$ (assuming that this is an integer) we obtain (also see Corollary~\ref{cor:asymptotic_rate} for a more precise discussion in the context of DI-QKD)
\begin{equation*}
    \Hup_{\alpha}(\bar{A}^k|\bar{B}^k W^k E) \geq \frac{k \ell}{8 \log|\cB|} h^2 - \mathcal{O}(k(\alpha - 1)).
\end{equation*}
In other words: If the individual channels $\cM_{i,j}$ produce entropy $h$, then the overall process after sampling still generates entropy at a rate scaling as $h^2$. Crucially, the above holds for arbitrary channels $\cM_{i,j}$ which need not satisfy any Markov-chain or non-signalling assumption. Because the above result works in a black-box manner, it frees protocol designers from the usual Markov-chain or non-signalling constraints imposed by the EAT.

Our second main result is that sampling makes the DI-QKD protocol with random post-selection~\cite{Xu_2022} secure against general attacks without raising its detection efficiency threshold.
\begin{result}
    There is a DI-QKD protocol which, in the asymptotic limit, has a positive key rate whenever the detection efficiency $\eta$ of Alice and Bob's devices satisfies $\eta \gtrsim 68.5\%$.
\end{result}
This result is particularly interesting since the threshold lies below the bound of $75\%$ derived in~\cite{Lukanowski_2023} for one-way communication in the same Bell scenario. To our knowledge, this establishes the first advantage of two-way over one-way communication in DI-QKD against general attacks.

\paragraph{Proof idea.} The main obstacle for proving our main result is that there are no known good Rényi generalizations of the conditional mutual information for $\alpha > 1$. We overcome this obstacle by using multi-index Schatten norms which have garnered recent attention in quantum information theory \cite{Fawzi_2026,Kochanowski_2026}.

\paragraph{Paper structure.} The remainder of the paper is structured as follows. In Section~\ref{sec:Renyi_sampling} we prove the main technical theorem behind our results (Theorem~\ref{thm:renyi_sampling}). In particular, we show that the Rényi entropy has the expected behaviour under sampling. Section~\ref{sec:Renyi_sampling} is fully self-contained since we believe that the techniques may be of independent interest. In Section~\ref{sec:sampling_eat} we extend Theorem~\ref{thm:renyi_sampling} to include statistical testing, which is crucial for applications in quantum cryptography. In Section~\ref{sec:DI-QKD_security} we show how our methods can be applied to prove the security of generic DI-QKD protocols, which may not satisfy any Markov-chain or non-signalling assumption. Finally, in Section~\ref{sec:outlook} we conclude with an outlook. A table summarizing important symbols is given in Appendix~\ref{sec:notation}.

\section{Sampling of Rényi entropy} \label{sec:Renyi_sampling} 

\paragraph{Device model.}
We consider a device with memory $R$. Initially the memory is in a state $\rho^{(0)}_{RE}$ and may be correlated with an environment $E$. The device is used in $k$ blocks of $\ell$ rounds each. Round $j$ of block $i$ is described by a channel
\begin{equation*}
    \cM_{i,j} \colon R \to R A_{i,j} B_{i,j},
\end{equation*}
which updates the memory $R$ and outputs two registers $A_{i,j}$ and $B_{i,j}$ with common alphabets $\cA$ and $\cB$. We think of $A_{i,j}$ as the private output and of $B_{i,j}$ as the public output of the round. The rounds are executed in lexicographic order $(1,1),\dots,(1,\ell),(2,1),\dots,(k,\ell)$. Write $V_{i,j}=B_{i,j}A_{i,j}$ and $V_i=V_{i,1}\cdots V_{i,\ell}$ for the raw data of block $i$. The state after all rounds is
\[
    \rho_{V^kRE}=(\cM_{k,\ell}\circ\cdots\circ\cM_{1,1})[\rho^{(0)}_{RE}].
\]
The only assumption on the device is a lower bound on the entropy of a single round that holds for every state in which the round may be started. That is, there are numbers $h_{ij}^{\alpha}$ such that
\begin{equation}\label{eq:assumption}
    \inf_{\omega_{RF}} \Hup_{\alpha}(A_{i,j}|B_{i,j}F)_{\cM_{i,j}[\omega]} \ge h^{\alpha}_{ij} \qquad \forall i,j.
\end{equation}
In \eqref{eq:assumption} the memory after the round is traced out. The system
$F$ stands for everything outside the device that may be correlated with the
memory before the round.

\paragraph{Sampling.} For each block an index $W_i\in\{1, \dots, \ell\}$ is drawn uniformly at random,
independently of all other data, and only round $W_i$ of block $i$ is kept.
Formally, the \emph{sampling channel} $\cK_i \colon V_i\to \bA_i \bB_i W_i$ is the channel
\begin{equation} \label{eq:K}
    \cK_{i}[X_{V_i}] = \frac{1}{\ell} \sum_{w=1}^{\ell} X_{A_{i,w} B_{i,w}} \otimes \ketbra{w}_{W_i},
\end{equation}
where the registers $A_{i,w}$ and $B_{i,w}$ get relabelled as $\bA_i$ and $\bB_i$. Let us abbreviate $S_i \coloneqq \bB_i W_i$ for the side information of block $i$. The state of interest is then $\rho_{\bA^k S^k E} = (\cK_1 \otimes \ldots \otimes \cK_k)[\rho_{V^kE}]$.

Our main result is the following theorem (proven in Sections~\ref{sec:raw}~to~\ref{sec:sampling_proof}).
\begin{theorem}[Quantum R\'enyi sampling]\label{thm:renyi_sampling}
Let $\alpha>1$ and assume \eqref{eq:assumption} at this order. Then for all $k,\ell\geq 1$,
\begin{equation}\label{eq:main}
    \Hup_\alpha(\bA^k|\bB^kW^kE)_\rho \ge \frac{1}{\ell} \sum_{i,j} h_{ij}^{\alpha} - 2 \frac{k}{\ell} \log |\cB| - k (\alpha - 1) D_{\ell}(|\cA|, |\cB|),
\end{equation}
where $D_{\ell}(|\cA|,|\cB|) = L_{|\cA|} + \frac{1}{\ell}L_{|\cA||\cB|\ell}$ and $L_{d} = \ln(2)\log^2(2 d)$.
\end{theorem}

\begin{remark} \label{rem:classical_B}
    If all the $B_{i,j}$ registers are classical, then the leakage term in Theorem~\ref{thm:renyi_sampling} can be improved from $2 \frac{k}{\ell} \log |\cB|$ to $\frac{k}{\ell} \log |\cB|$.
\end{remark}

\paragraph{Proof idea.}
To illustrate the challenges in proving Theorem~\ref{thm:renyi_sampling}, let us consider the following proof for the von Neumann entropy.
Let us denote by $A_i$ and $B_i$ all private and public registers in block $i$. For simplicity, let us also assume that $B_{i,j}$ are all classical and that $E$ is trivial. Write $X_i = A^{i-1} (A_{i})^{W_{i}-1}$ and $Y_i = B^{i-1} (B_{i})^{W_{i}-1}$ for the prior outputs. By the chain rule we have
\begin{equation}
\begin{aligned}
    H(\bar{A}^k|\bar{B}^k W^k)
    =& \sum_{i} H(\bar{A}_i|\bar{A}^{i-1}\bar{B}^k W^k) \\
    \geq& \sum_{i} H(\bar{A}_i|X_i Y_i \bar{B}^k W^k) \\
    =& \sum_{i} \left( H(\bar{A}_i|X_i Y_i \bar{B}^i W^k) -  I(\bar{A}_i:\bar{B}_{i+1}^k|X_i Y_i \bar{B}^{i} W^k) \right).
\end{aligned}
\end{equation}
The conditional entropy term is large by assumption. To bound the leakage term we use
\begin{equation}
\begin{aligned}
    I(\bar{A}_i:\bar{B}_{i+1}^k|X_i Y_i \bar{B}^{i} W^k)
    \leq& I(\bar{A}_i \bar{B}_i:\bar{B}_{i+1}^k|X_i Y_i \bar{B}^{i-1} W^k) \\
    =& I(\bar{A}_i \bar{B}_i:\bar{B}_{i+1}^k|X_i Y_i W^k) \\
    =& \sum_{j \in [\ell]} \frac{1}{\ell} I(A_{i,{j}} B_{i,{j}}:\bar{B}_{i+1}^k|A^{i-1} (A_i)^{j-1} B^{i-1} (B_i)^{j-1} W^k, W_i=j) \\
    =& \frac{1}{\ell} I(A_i B_i:\bar{B}_{i+1}^k|A^{i-1} B^{i-1} W^k),
\end{aligned}
\end{equation}
where we used the chain rule for the conditional mutual information. Observe that
\begin{equation}
\begin{aligned}
    I(A_i B_i:\bar{B}_{i+1}^k|A^{i-1} B^{i-1} W^k)
    =& H(\bar{B}_{i+1}^k|A^{i-1} B^{i-1} W^k) - H(\bar{B}_{i+1}^k|A^{i} B^{i} W^k) \\
    \leq& H(\bar{B}_{i}^k|A^{i-1} B^{i-1} W^k) - H(\bar{B}_{i+1}^k|A^{i} B^{i} W^k),
\end{aligned}
\end{equation}
where we used classicality of $B$ and strong subadditivity. Let us introduce $F_i \coloneqq H(\bar{B}_{i+1}^k|A^{i} B^{i} W^k)$. Then a telescoping argument gives
\begin{equation}
    \sum_i I(A_i B_i:\bar{B}_{i+1}^k|A^{i-1} B^{i-1} W^k) \leq \sum_i (F_{i-1} - F_{i}) = F_{0} - F_{k} = H(\bar{B}^k|W^{k}) \leq k \log |\cB|.
\end{equation}
which finishes the proof.

The main obstacle in trying to generalize this argument to Rényi entropies is that we have no good Rényi generalization of the conditional mutual information (see \cite{Berta_2015} for prior attempts and \cite{George_2026,Rubboli_2026} for recent work on the range $\alpha < 1$). Instead, the proof uses \emph{multi-index Schatten norms}. They have three features that are crucial for the proof. First, $\Hup_\alpha(A|B)$ can be expressed as such a norm. Second, a channel acts as a bounded map between such norms, and these bounds multiply when channels are composed. Third, the norm depends on the \emph{order} of the registers, and this order encodes which register counts as side information for which other register. This last feature will be our substitute for the conditional mutual information. A more detailed overview of the proof is given at the start of Section~\ref{sec:proof_overview}.

We begin by introducing the main technical tools required for the proof of Theorem~\ref{thm:renyi_sampling}.

\subsection{Preliminaries}\label{sec:prelims}

\subsubsection{Entropies}\label{sec:entropies}
For an operator $X$ and $p\in[1,\infty)$ let $\norm{X}_p=(\tr|X|^p)^{1/p}$ be the Schatten $p$-norm, and let $\norm{X}_\infty$ be the operator norm. For a state $\rho$ and a positive semidefinite operator $\sigma$ whose support contains the support of $\rho$, the sandwiched R\'enyi divergence of order $\alpha\in(1,\infty)$ \cite{Lennert_2013,Wilde_2014} is
\begin{equation} \label{eq:divergences}
    D_\alpha(\rho,\sigma)=\frac{\alpha}{\alpha-1} \log\norm{\sigma^{\frac{1-\alpha}{2\alpha}} \rho \sigma^{\frac{1-\alpha}{2\alpha}}}_\alpha .
\end{equation}
Otherwise $D_\alpha(\rho,\sigma) = \infty$. For a bipartite state $\rho_{AB}$ the sandwiched conditional R\'enyi entropy and its optimized version are
\begin{equation}\label{eq:entropies}
    H_{\alpha}(A|B)_{\rho} = -D_{\alpha}(\rho_{AB}, \1_{A} \otimes \rho_{B}) \quad \text{and} \quad \Hup_\alpha(A|B)_\rho = -\min_{\sigma_B\in\cD(B)} D_\alpha(\rho_{AB}, \1_A \otimes \sigma_B).
\end{equation}

\begin{fact}[Monotonicity and continuity of R\'enyi entropies]\label{fact:cont}
    Let $\rho_{AB}$ be a state, $\beta \geq \alpha > 1$ and $L_{|A|}=\ln(2)\log^2(2|A|)$.
    \begin{enumerate}[label=(\alph*)]
        \item $\Hup_{\beta}(A|B)_\rho \leq \Hup_\alpha(A|B)_\rho \leq H(A|B)_\rho$ and $\Hup_\alpha(A|B)_\rho\le\log |A|$.
        \item $\Hup_\alpha(A|B)_\rho\ge H(A|B)_\rho-(\alpha - 1) L_{|A|}$.
    \end{enumerate}
    In particular $\lim_{\alpha \downarrow 1}\Hup_\alpha(A|B)_\rho=H(A|B)_\rho$.
\end{fact}

Part (a) follows from the standard properties of the sandwiched R\'enyi divergence~\cite{Lennert_2013}.
Part (b) follows from Lemma~\ref{lem:renyi_continuity} in Appendix~\ref{app:renyi_continuity} since $\Hup_\alpha(A|B)_\rho\ge H_\alpha(A|B)_\rho$ by \eqref{eq:entropies}.

\subsubsection{Multi-index Schatten norms}
Our main technical tool will be the multi-index Schatten norms which can be thought of as a multi-index generalization of the optimized Rényi entropy.

\begin{definition}[Multi-index Schatten norm]\label{def:norm}
    Let $Q_1,\dots,Q_n$ be quantum systems and $q_1,\dots,q_n\in[1,\infty]$. We call $\cQ=(Q_1{:}q_1,\dots,Q_n{:}q_n)$ an \emph{index list}. For an operator $X$ on $Q_1\cdots Q_n$ the norm $\norm{X}_{\cQ}$ is defined by recursion on $n$. For $n=1$ it is the Schatten norm $\norm{X}_{q_1}$. For $n\ge2$ let $\frac{1}{r} = \big|\frac1{q_1}-\frac1{q_2}\big|$ and let $\cQ'=(Q_1Q_2{:}q_2,\,Q_3{:}q_3,\dots,Q_n{:}q_n)$ be the list with $n-1$ entries in which $Q_1Q_2$ is regarded as a single system. Then
    \begin{equation}\label{eq:def-norm}
        \norm{X_{Q^n}}_{\cQ}=
        \begin{cases}
        \inf\big\{\norm{F_{Q_1}}_{2r} \norm{Y_{Q^n}}_{\cQ'} \norm{G_{Q_1}}_{2r} : X_{Q^n} = F_{Q_1} Y_{Q^n} G_{Q_1} \big\}
        & \text{if } q_1\le q_2,\\[4pt]
        \sup\big\{\norm{F_{Q_1} X_{Q^n} G_{Q_1}}_{\cQ'} : \norm{F_{Q_1}}_{2r} \leq 1, \norm{G_{Q_1}}_{2r} \leq 1 \big\}
        & \text{if } q_1\ge q_2,
        \end{cases}
    \end{equation}
    where $F_{Q_1}, G_{Q_1}$ range over operators on $Q_1$ and $Y_{Q^n}$ over operators on $Q_1 \cdots Q_n$. For $q_1=q_2$ both lines equal $\norm{X}_{\cQ'}$.
\end{definition}

The list is ordered, and the order matters. We write $(\cQ,\cP)$ for the concatenation of two lists. The order in which the systems in the subscript of $X$ are written is irrelevant; only the order in the index list counts. Nevertheless we will, when possible, keep the order consistent.

Definition~\ref{def:norm} is the iterated operator-valued Schatten norm $\mathcal S_{q_1}[Q_1;\mathcal S_{q_2}[Q_2;\cdots]]$ of Pisier~\cite{Pisier_1998}, written in the variational form of \cite[Theorem~2.1, Definition~3 and Remark~2.4]{Kochanowski_2026}. The notation $(Q{:}q,P{:}p)$ is that of \cite{Fawzi_2026,Kochanowski_2026}.

\begin{remark}[Operational interpretation] \label{rem:op_interp}
    To make sense of the facts in Section~\ref{sec:norm_properties} below and the proofs that follow, it may be useful to think of systems with index $1$ as public side information and systems with index $\alpha > 1$ as private information. Unlike standard conditional entropies, private registers are only conditioned on registers \emph{to their left}. For instance in the norm
    \begin{equation}
        \norm{\rho}_{(A:1,\,B:\alpha,\,C:1,\,D:\alpha)}
    \end{equation}
    the register $B$ is conditioned only on $A$ (but not $C$) whereas the register $D$ is conditioned on $A$, $B$, and $C$. Also note that, unlike entropies, the norms quantify certainty rather than uncertainty.
\end{remark}

\subsubsection{Properties of the norms} \label{sec:norm_properties}
In all statements below the indices lie in $[1,\infty]$, and $\cQ,\cP$ denote arbitrary index lists (possibly empty) on systems different from the ones shown.

\begin{fact}[Basic properties] \label{fact:basic}
    \leavevmode
    \begin{enumerate}[label=(\alph*)]
    \item $\norm{\cdot}_{\cQ}$ is a norm. It is invariant under local unitaries:
    $\norm{(U_1\otimes\cdots\otimes U_n)X(U_1'\otimes\cdots\otimes U_n')}_{\cQ}
    =\norm{X}_{\cQ}$ for unitaries $U_m,U_m'$ on $Q_m$.
    \item Adjacent registers with the same index can be merged and reordered:
    \[
    \norm{X}_{(\cQ,\,A:p,\,B:p,\,\cP)}=\norm{X}_{(\cQ,\,AB:p,\,\cP)}
    =\norm{X}_{(\cQ,\,B:p,\,A:p,\,\cP)} .
    \]
    In particular $\norm{X}_{(Q_1:p,\dots,Q_n:p)}=\norm{X}_p$.
    \end{enumerate}
\end{fact}
\noindent\emph{References.} \cite[Theorem~1.9]{Pisier_1998} and
\cite[Theorem~2.5, Corollary~3.1]{Kochanowski_2026}. Both parts also follow from
Definition~\ref{def:norm} by induction on the number of registers.

\begin{fact}[Relation to Rényi entropy]\label{fact:entropy}
For every state $\rho_{FA}$ and every $\alpha>1$,
\[
 \norm{\rho_{FA}}_{(F:1,\,A:\alpha)}
 =2^{-\big(1-\frac{1}{\alpha} \big)\Hup_\alpha(A|F)_\rho}.
\]
\end{fact}
\noindent\emph{References.} \cite{Devetak_2006} and \cite[Section~2.5]{Fawzi_2026}.

\begin{fact}[{A trailing index $1$ is a partial trace \cite[Corollary~2.3]{Kochanowski_2026}}] \label{fact:trace}
For every positive semidefinite operator $X$ on the systems of $\cQ$ and $Z$,
\[
    \norm{X}_{(\cQ,\,Z:1)}=\norm{\tr_Z[X]}_{\cQ} .
\]
\end{fact}

\begin{fact}[Swapping two registers]\label{fact:swap}
If $p\le q$, then
\[
 \norm{X}_{(\cQ,\,B:q,\,A:p,\,\cP)} \leq \norm{X}_{(\cQ,\,A:p,\,B:q,\,\cP)} .
\]
In words: moving a register with small index to the left increases the norm. This can be understood as a generalized data-processing inequality by Remark~\ref{rem:op_interp}.
\end{fact}
\noindent\emph{References.} \cite[Theorem~3.1]{Kochanowski_2026}. Without the
additional lists $\cQ,\cP$ this is \cite[Corollary~1.10]{Pisier_1998}. In the classical case it is Minkowski's integral inequality.

\begin{fact}[Interpolation]\label{fact:interp}
    Let $X\ne0$ be an operator on $Q_1\cdots Q_n$. For $p^0,p^1\in[1,\infty]^n$ and $\theta\in[0,1]$ define $p^\theta$ by $\frac{1}{p^\theta} = (1-\theta)\frac{1}{p^0} + \theta\frac{1}{p^1}$. Then
    \[
        \norm{X}_{(Q_1:p^\theta_1,\dots,Q_n:p^\theta_n)} \leq \norm{X}_{(Q_1:p^0_1,\dots,Q_n:p^0_n)}^{\,1-\theta} \norm{X}_{(Q_1:p^1_1,\dots,Q_n:p^1_n)}^{\,\theta}.
    \]
    Equivalently, the function
    \[
        \big(\tfrac1{p_1},\dots,\tfrac1{p_n}\big) \mapsto \log\norm{X}_{(Q_1:p_1,\,\dots,\,Q_n:p_n)}
    \]
    is convex on $[0, 1]^n$.
\end{fact}
\noindent\emph{References.} By \cite[Corollary~1.4]{Pisier_1998}, applied
register by register from the inside to the outside, the space with indices $p^\theta$ is the complex interpolation space of exponent $\theta$ between the spaces with indices $p^0$ and $p^1$. The inequality is then a general property of complex interpolation \cite[Chapter~4]{Bergh_1976}.

\subsubsection{Completely bounded norm}
We will also need the norm of quantum channels. The following definition can be thought of as a generalization of the diamond norm.
\begin{definition}[Completely bounded norm]\label{def:cb}
    Let $\Phi$ be a linear map from operators on $Q=Q_1\cdots Q_n$ to operators on $P=P_1\cdots P_m$, and let $\cQ$ and $\cP$ be index lists on these systems. Then
    \[
    \norm{\Phi}_{\cb,\,\cQ\to\cP}
    =\sup_{F}\ \sup_{X\ne0}\
    \frac{\norm{(\cI_F\otimes\Phi)[X_{FQ}]}_{(F:1,\,\cP)}}{\norm{X}_{(F:1,\,\cQ)}} ,
    \]
    where $F$ ranges over all finite-dimensional systems and $X$ over all operators on $FQ$.
\end{definition}

Giving the reference system $F$ another index $t\in[1,\infty]$ does not change the value \cite[Lemma~1.7]{Pisier_1998}, \cite[Lemma~3.1]{Kochanowski_2026}.

\begin{fact}[Completely positive maps]\label{fact:cp}
Let $\Phi \colon Q \to P$ be completely positive. Then
\begin{enumerate}[label=(\alph*)]
    \item \emph{Positive inputs suffice.} In Definition~\ref{def:cb} one may restrict the supremum to positive semidefinite $X=\xi_{FQ}$.
    \item \emph{Spectators.} Let $\cE$ and $\cT$ be index lists on further systems $E$ and $T$. Then for every operator $X$ on $EQT$,
    \begin{equation*}
        \norm{(\cI_E \otimes \Phi \otimes \cI_T)[X]}_{(\cE,\,\cP,\,\cT)} \leq \norm{\Phi}_{\cb,\,\cQ\to\cP}\ \norm{X}_{(\cE,\,\cQ,\,\cT)} .
    \end{equation*}
    The registers of $\cE$ stand to the left of the registers on which $\Phi$ acts, those of $\cT$ to the right.
\end{enumerate}
\end{fact}
\noindent\emph{References.} (a) is \cite[Corollary~3.2]{Kochanowski_2026} applied to
$\cI_F \otimes \Phi$. For (b), \cite[Theorem~3.2]{Kochanowski_2026} applied to the completely positive map $\cI_E \otimes \Phi$ removes the identity on the registers $T$, and \cite[Lemma~3.1]{Kochanowski_2026} bounds the norm of $\cI_E \otimes \Phi$ with the outer list $\cE$ by the completely bounded norm.

\begin{remark}[Entropic reading of Fact~\ref{fact:cp}] \label{rem:chain}
Let $\cN_{R\to A}$ be a channel. By
Facts~\ref{fact:cp}~(a) and~\ref{fact:entropy},
\[
    \norm{\cN}_{\cb,\,(R:1)\to(A:\alpha)} = 2^{-\big(1 - \frac{1}{\alpha}\big) \inf_{\omega}\Hup_\alpha(A|F)_{\cN[\omega]}} ,
\]
where the infimum is over all systems $F$ and states $\omega_{RF}$. The completely bounded norm is thus determined by the minimal output conditional entropy of the channel. Fact~\ref{fact:cp}~(b) with $\cE=(E{:}1)$ and $\cT=(T{:}\alpha)$ then reads
\begin{equation*}
    \Hup_\alpha(AT|E)_{\cN[\rho]}\ \ge\ \Hup_\alpha(T|RE)_\rho +\inf_{\omega}\Hup_\alpha(A|F)_{\cN[\omega]} \qquad \text{for all states }\rho_{RTE},
\end{equation*}
which is a form of the chain rule \cite[Corollary~4.6]{Fawzi_2026}. The proof
below uses the same mechanism with longer index lists.
\end{remark}

\subsection{Proof overview} \label{sec:proof_overview}

For any $\alpha > 1$ we denote by $\alpha' \coloneqq 1 - \frac{1}{\alpha}$. Note that this deviates from the convention that $\alpha'$ denotes the Hölder dual of $\alpha$ (in our notation the Hölder dual is given by $1/\alpha'$). We define $q$ by
\begin{equation} \label{eq:def_q}
    1 - \frac{1}{q} = \frac{1}{\ell} \left( 1 - \frac{1}{\alpha} \right),
\end{equation}
that is $q' = \frac{\alpha'}{\ell}$. We remark that $1 < q \leq \alpha$.

By Facts~\ref{fact:basic}~(b) and~\ref{fact:entropy},
\begin{equation}\label{eq:goal}
    2^{-\alpha' \Hup_\alpha(\bA^k|S^kE)_\rho} = \norm{\rho_{ES^k\bA^k}}_{(E:1,S^k:1,\bar{A}^k:\alpha)}.
\end{equation}
Theorem~\ref{thm:renyi_sampling} is therefore an upper bound on a norm of the final
state.

We denote the \emph{chronological index list} of block $i$ by
\begin{equation} \label{eq:def_seq_index}
    \cV_i \coloneqq (B_{i,1}{:}1,\,A_{i,1}{:}q,\, B_{i,2}{:}1,\,A_{i,2}{:}q, \ldots, B_{i,\ell}{:}1,\,A_{i,\ell}{:}q).
\end{equation}
Public bits have index $1$, private bits have index $q$, and the registers appear in the order in which the device produces them. As in Remark~\ref{rem:op_interp}, a public bit does not count as side information about private bits to its left. This matches assumption \eqref{eq:assumption}, which bounds the entropy of $A_{i,j}$ given $B_{i,j}$ and the past, but says nothing about what later public bits reveal.

The basic structure of the proof is the following chain of inequalities
\begin{align*}
    2^{-\alpha' \Hup_{\alpha}(\bA^k|S^k E)} \,=\,& \norm{\rho_{E S^k \bar{A}^k}}_{(E:1,\,S^k:1,\,\bar{A}^k:\alpha)} & \text{Fact~\ref{fact:entropy}} \\
    \,\lesssim\,& 2^{\frac{k}{\ell} \alpha' \log |\cB|} \norm{\rho_{E S^k \bar{A}^k}}_{(E:1,\,S^k:q,\,\bar{A}^k:\alpha)} & \text{Change of index (Lemma~\ref{lem:change_of_index})} \\
    \,\lesssim\,& 2^{2 \frac{k}{\ell} \alpha' \log |\cB|} \norm{\rho_{E V^k}}_{(E:1,\,\cV^k)} & \text{Sampling (Lemma~\ref{lem:sampling})} \\
    \,\leq\,& 2^{2 \frac{k}{\ell} \alpha' \log |\cB|} 2^{- \frac{\alpha'}{\ell} \sum_{i,j} h_{ij}^\alpha} & \text{Raw entropy (Lemma~\ref{lem:raw})}
\end{align*}
Taking the logarithm, this then gives the desired inequality.
We begin by showing that the chronological index lists $\cV_i$ guarantee large entropy of the raw data (i.e., the last inequality).

\subsection{Entropy of the raw data}\label{sec:raw}
By Fact~\ref{fact:entropy}, the Rényi entropy $\Hup_{q}$ can be written as a norm with index list $(1, q)$. The following lemma generalizes this to the case where the indices $1$ and $q$ appear in interleaved order according to the chronological index list $\cV^k = (\cV_ 1, \ldots, \cV_k)$. Crucially, the lemma does not require any Markov-chain conditions since the indices are already in chronological order.
\begin{lemma}\label{lem:raw}
Assume \eqref{eq:assumption} and let $\cV_i$ be as in \eqref{eq:def_seq_index}. Then
\begin{equation}
    \norm{\rho_{EV^k}}_{(E:1,\,\cV^k)} \leq 2^{-\frac{1}{\ell} \alpha' h^{\alpha}_{\mathrm{tot}}},
\end{equation}
where $h^{\alpha}_{\mathrm{tot}} = \sum_{i,j} h^{\alpha}_{ij}$.
\end{lemma}

\begin{proof}
\emph{One round.} Fix a round $i,j$, and write $\cM_{i,j} \colon R\to R' B A$ for its channel, where $R' \cong R$ denotes the memory after the round. We claim
\begin{equation}\label{eq:one-round}
    \norm{\cM_{i,j}}_{\cb,\,(R:1)\to(B:1,\,A:q,\,R':1)} \le c_{i,j}^{\alpha} \coloneqq 2^{-q' h_{ij}^{\alpha}} .
\end{equation}
By Fact~\ref{fact:cp}~(a) it suffices to consider a positive semidefinite input $\omega_{FR}$, and by homogeneity we may take $\tr\omega=1$. Then $\norm{\omega}_{(F:1,R:1)}=\norm{\omega}_1=1$. Let $\tau=(\cI_F \otimes \cM_{i,j})[\omega]$, a state on $FBAR'$. Then
\begin{align*}
    \norm{\tau}_{(F:1,\,B:1,\,A:q,\,R':1)}
    &=\norm{\tau_{FBA}}_{(FB:1,\,A:q)}
    && \text{Facts~\ref{fact:trace} and~\ref{fact:basic}~(b)}\\
    &=2^{-q' \Hup_q(A|FB)_\tau}
    && \text{Fact~\ref{fact:entropy}} \\
    &\leq 2^{-q' \Hup_{\alpha}(A|FB)_\tau}
    && \text{Fact~\ref{fact:cont}(a) and $q \leq \alpha$} \\
    &\le2^{-q' h_{ij}^{\alpha}}
    && \text{Assumption \eqref{eq:assumption}.}
\end{align*}

\emph{All rounds.} Number the rounds $1,\dots,k\ell$ in chronological order and write $B_n,A_n,\cM_n$ for the outputs and the channel of round $n$. Let $\rho^{(n)}$ be the state of $EB_1A_1\cdots B_nA_nR$ after $n$ rounds and
\begin{equation*}
    \Gamma_n = (E{:}1,\ B_1{:}1,\ A_1{:}q,\ \dots,\ B_n{:}1,\ A_n{:}q,\ R{:}1).
\end{equation*}
Then $\rho^{(n)}=\cM_{n}[\rho^{(n-1)}]$, where $\cM_{n}$ acts on the last register $R$ of $\Gamma_{n-1}$ and all other registers stand to its left. Fact~\ref{fact:cp}~(b) with $\cE=(E{:}1,B_1{:}1,\dots,A_{n-1}{:}q)$ and empty $\cT$, together with \eqref{eq:one-round}, gives $\norm{\rho^{(n)}}_{\Gamma_n}\le c_{i,j}^{\alpha}\,\norm{\rho^{(n-1)}}_{\Gamma_{n-1}}$, where $(i,j)$ is the $n$-th round. Since $\norm{\rho^{(0)}}_{(E:1,\,R:1)}=1$, we get $\norm{\rho^{(k\ell)}}_{\Gamma_{k\ell}}\leq \prod_{i,j} c_{i,j}^\alpha = 2^{- \frac{1}{\ell} \alpha' h^{\alpha}_{\mathrm{tot}}}$, using $\ell q' = \alpha'$. Finally $\Gamma_{k\ell}=(E{:}1,\,\cV_1,\dots,\cV_k,\,R{:}1)$, and the trailing register $R$ is removed by Fact~\ref{fact:trace}.
\end{proof}

In the proof, the registers $B_n$ are never moved to the left of earlier private registers. This is why no Markov or non-signalling condition is needed.

\subsection{Sampling one block}\label{sec:sampling}

For a single private register, Facts~\ref{fact:entropy} and~\ref{fact:cont}~(a) give $\norm{\xi_{FA}}_{(F:1,A:p)} = 2^{-p' \Hup_p(A|F)} \geq 2^{-p' H(A|F)}$. The following lemma extends this to lists in which registers with index $p$ and registers with index $1$ appear in an arbitrary order.
\begin{lemma}\label{lem:vn}
Let $\xi$ be a state on $FX_1\cdots X_n$, let $T\subseteq\{1,\dots,n\}$,
let $p \in (1,\infty)$. Give $X_m$ the index $p_m = p$ if
$m\in T$ and $p_m=1$ otherwise. Then
\begin{equation}
    \log\norm{\xi}_{(F:1,\,X_1:p_1,\dots,X_n:p_n)} \ge -p' \sum_{m\in T}H(X_m|X^{m-1} F)_\xi .
\end{equation}
\end{lemma}

\begin{proof}
For $x\in[0,1)^n$ let
\[
 f(x)=\log\norm{\xi}_{(F:1,\ X_1:\frac1{1-x_1},\ \dots,\ X_n:\frac1{1-x_n})}.
\]
The reciprocal indices $1-x_m$ are affine in $x$, so $f$ is convex by
Fact~\ref{fact:interp}, and $f(0)=\log\norm{\xi}_1=0$. For a direction
$v\in[0,\infty)^n$ let
\[
    D_{f}(v) \coloneqq \lim_{\varepsilon\downarrow0}\frac{f(\varepsilon v)}{\varepsilon}
\]
be the derivative of $f$ at the origin in the direction $v$. Convexity and $f(0)=0$ give $f(\varepsilon v)\le\frac{\varepsilon}{\varepsilon'}f(\varepsilon'v)$ for $0<\varepsilon<\varepsilon'$. Hence $f(\varepsilon v)/\varepsilon$ is nondecreasing in $\varepsilon$, the limit exists in $[-\infty,\infty)$, and
\begin{equation} \label{eq:tangent}
    D_{f}(v) = \lim_{\varepsilon \downarrow 0} \frac{f(\varepsilon v)}{\varepsilon} \leq \lim_{\varepsilon \downarrow 0} \frac{\varepsilon}{\varepsilon'} \frac{f(\varepsilon' v)}{\varepsilon} = \frac{f(\varepsilon' v)}{\varepsilon'} \quad\iff\quad f(\varepsilon v) \geq \varepsilon D_{f}(v)
\end{equation}
In words, $f$ lies above its tangent at the origin. Convexity also gives $f(\varepsilon(u+v))\le\frac12f(2\varepsilon u)+\frac12f(2\varepsilon v)$. Dividing by $\varepsilon$ and letting $\varepsilon\downarrow0$ shows that $D_{f}$ is subadditive:
\begin{equation}\label{eq:subadditive}
    D_{f}(u+v) \le D_{f}(u) + D_{f}(v).
\end{equation}

In two kinds of directions $D_{f}$ is a von Neumann entropy. Let $e_m$ be the $m$-th unit vector, $\ones = \sum_me_m$ and $p_\varepsilon=\frac1{1-\varepsilon}$. At $x=\varepsilon\ones$ all registers $X_m$ have the index $p_\varepsilon$, so Facts~\ref{fact:basic}~(b) and~\ref{fact:entropy} give $f(\varepsilon\ones) = -\varepsilon\,\Hup_{p_\varepsilon}(X_1\cdots X_n|F)_\xi$. At $x=\varepsilon e_m$ the registers after $X_m$ have index $1$ and are traced out by Fact~\ref{fact:trace}, and the registers $X_{<m}=X_1\cdots X_{m-1}$ before $X_m$ have index $1$ and merge with $F$ by Fact~\ref{fact:basic}~(b), so $f(\varepsilon e_m)=-\varepsilon\,\Hup_{p_\varepsilon}(X_m|FX_{<m})_\xi$. Since $p_\varepsilon\downarrow1$ as $\varepsilon\downarrow0$, Fact~\ref{fact:cont} gives
\begin{equation}\label{eq:derivatives}
    D_{f}(\ones) = -H(X_1\cdots X_n|F)_\xi, \qquad D_{f}(e_m) = -H(X_m|X^{m-1} F)_\xi .
\end{equation}

Now let $a=\sum_{m\in T}e_m$, so that $\ones=a+\sum_{m\notin T}e_m$. By \eqref{eq:subadditive}, applied repeatedly, by \eqref{eq:derivatives} and by the chain rule $H(X^n|F) = \sum_{m=1}^n H(X_m|X^{m-1} F)$,
\[
    D_{f}(a) \geq D_{f}(\ones) - \sum_{m\notin T}D_{f}(e_m) = -\sum_{m\in T} H(X_m|X^{m-1} F)_\xi.
\]
Finally \eqref{eq:tangent} gives $f(p' a)\ge p'\,D_{f}(a)$, and $f(p' a)$ is the left-hand side of the lemma because $\frac1{1-p'} = p$.
\end{proof}

In the next lemma $A = A_{1} \cdots A_{\ell}$ and $B = B_{1} \cdots B_{\ell}$ are the raw data of one block with index list $\cV=(B_1{:}1,A_1{:}q,\dots,B_{\ell}{:}1,A_{\ell}{:}q)$, and $\cK\colon V\to S\bA$ with $S=W\bB$ is the sampling channel \eqref{eq:K}. Intuitively, since the sampling channel $\cK$ picks one of the registers at random, we expect that it should preserve the entropy. The next lemma makes this precise.

\begin{lemma}\label{lem:sampling}
    Let $\alpha>1$ and define $q$ by \eqref{eq:def_q}. Then
    \begin{equation}
    \begin{aligned}
        \norm{\cK}_{\cb,\,\cV\to(S:q,\,\bA:\alpha)} \leq& \ell^{-\alpha'/\ell}\,2^{\,\alpha'(\alpha - 1) D_{\ell} + \alpha'/\ell \log|\bB|}, \\
        \norm{\cP_{\bar{B}} \circ \cK}_{\cb,\,\cV\to(S:q,\,\bA:\alpha)} \leq& \ell^{-\alpha'/\ell}\,2^{\,\alpha'(\alpha - 1) D_{\ell}},
    \end{aligned}
    \end{equation}
    where $\cP_{\bar{B}}$ is the pinching channel in an arbitrary ONB of $\bB$ and $D_{\ell}=D_{\ell}(|\bA|,|\bB|)$ as in Theorem~\ref{thm:renyi_sampling}.
\end{lemma}

\begin{proof}
By Fact~\ref{fact:cp}~(a) we have to bound, for an arbitrary system $F$ and a positive semidefinite $\xi_{FAB}$ with $\tr\xi=1$, the ratio of the norm of $\cI_{F} \otimes \cK[\xi]$ to the norm of $\xi$.

\paragraph{Norm of the output.}
The norm at the output is somewhat annoying to evaluate since $S$ has the index $q$ but $\bar{A}$ has the index $\alpha$. We overcome this by interpolating the endpoints $(S{:}1,\bar{A}{:}\alpha)$ and $(S{:}\alpha,\bar{A}{:}\alpha$) both of which correspond to Rényi entropies (with different conditioning systems). We begin by computing the von Neumann entropy which we will then relate to the Rényi entropy by continuity. Put
\begin{equation*}
    h \coloneqq \frac{1}{\ell} \sum_{j=1}^\ell H(A_j|B_j F)_{\xi}.
\end{equation*}
Let us denote $\zeta_{\bar{A} \bar{B} W F} = \cK[\xi_{F A B}]$. Conditioning on the classical register $W$ gives \begin{equation*}
    H(\bA|S F)_{\zeta} = H(\bA|W\bar{B} F)_{\zeta} = \frac{1}{\ell} \sum_{j=1}^{\ell} H(A_j|B_j F)_{\xi} = h
\end{equation*}
and by DPI this implies $H(\bar{A}|SF)_{\cP[\zeta]} \geq h$. Since $W$ is uniform and independent of $F$,
\begin{align}
    &H(S\bA|F)_{\zeta} = H(W|F)_\zeta+H(\bB|WF)_\zeta+H(\bA|W\bB F)_\zeta \geq \log \ell - \log |\bB| + h \\
    &H(S\bA|F)_{\cP[\zeta]} = H(W|F)_{\cP[\zeta]} + H(\bB|WF)_{\cP[\zeta]} + H(\bA|W\bB F)_{\cP[\zeta]} \geq \log \ell + h,
\end{align}
where, for the second inequality, we used that $H(\bar{B}|WF)_{\cP[\zeta]} \geq 0$ since $\cP[\zeta]$ is classical on $\bB$.

By Facts~\ref{fact:basic}~(b) and~\ref{fact:entropy}, and then Fact~\ref{fact:cont}~(b) for the registers $\bA$ (dimension $|\bA|$) and $S\bA$ (dimension $|\bA||\bB|\ell$),
\begin{align*}
    \log\norm{\zeta}_{(F:1,\,S:1,\,\bA:\alpha)} &=-\alpha'\,\Hup_\alpha(\bA|FS)_\zeta \leq -\alpha'\,(h - (\alpha - 1) L_{|\bA|}),\\
    \log\norm{\zeta}_{(F:1,\,S:\alpha,\,\bA:\alpha)} &= -\alpha'\,\Hup_\alpha(S\bA|F)_\zeta \leq -\alpha'\,(h + \log \ell - \log |\bB| - (\alpha - 1) L_{|\bA||\bB|\ell}) \\
    \log\norm{\cP[\zeta]}_{(F:1,\,S:1,\,\bA:\alpha)} &=-\alpha'\,\Hup_\alpha(\bA|FS)_{\cP[\zeta]} \leq -\alpha'\,(h - (\alpha - 1) L_{\abs{\bA}}),\\
    \log\norm{\cP[\zeta]}_{(F:1,\,S:\alpha,\,\bA:\alpha)} &=-\alpha'\,\Hup_\alpha(S\bA|F)_{\cP[\zeta]} \leq -\alpha'\,(h+\log \ell - (\alpha - 1) L_{|\bA||\bB|\ell}).
\end{align*}
We interpolate the indices $S{:}1$ and $S{:}\alpha$ to bound the norm at the index $S{:}q$. A simple calculation shows that (compare \eqref{eq:def_q})
\begin{equation}
    \frac{1}{q} = \left( 1 - \frac{1}{\ell} \right) \cdot 1 + \frac{1}{\ell} \cdot \frac{1}{\alpha}.
\end{equation}
Hence, Fact~\ref{fact:interp} gives
\begin{equation} \label{eq:bound_numerator}
\begin{aligned}
    &\log\norm{\zeta}_{(F:1,\,S:q,\,\bA:\alpha)} \\
    \leq& \left(1 - \frac{1}{\ell} \right) \log \norm{\zeta}_{(F:1,\,S:1,\,\bar{A}:\alpha)} + \frac{1}{\ell} \log \norm{\zeta}_{(F:1,\,S:\alpha,\,\bar{A}:\alpha)} \\
    \leq& \Big(1-\frac{1}{\ell}\Big) \big[-\alpha'(h - (\alpha - 1) L_{|\bA|})\big] + \frac{1}{\ell}\big[-\alpha'(h + \log \ell - \log |\bB| - (\alpha - 1) L_{|\bA||\bB|\ell})\big] \\
    \leq& -\alpha'\,h - \frac{\alpha'}{\ell} \log \ell + \frac{\alpha'}{\ell} \log |\bB| + \alpha'(\alpha - 1)\,\
    \Big(L_{|\bA|} + \frac{1}{\ell} L_{|\bA||\bB|\ell}\Big)
\end{aligned}
\end{equation}
and similarly
\begin{equation} \label{eq:bound_numerator_pinch}
\begin{aligned}
    \log\norm{\cP[\zeta]}_{(F:1,\,S:q,\,\bA:\alpha)} \leq& -\alpha'\,h - \frac{\alpha'}{\ell} \log \ell + \alpha'(\alpha - 1)\,\big(L_{|\bA|} + \frac{1}{\ell} L_{|\bA||\bB| \ell}\big).
\end{aligned}
\end{equation}

\paragraph{Norm of the input.}
Apply Lemma~\ref{lem:vn} to $\xi$ with the $n = 2\ell$ registers $B_1,A_1,\dots,B_{\ell},A_{\ell}$ and with $T$ the set of positions of $A_1,\dots,A_{\ell}$. With $Y_j = B_1 A_1\cdots B_{j-1}A_{j-1}B_j$ it gives
\begin{equation} \label{eq:bound_denominator}
    \log\norm{\xi}_{(F:1,\,\cV)} \geq -q'\sum_{j=1}^{\ell} H(A_j|Y_j F)_\xi \ge -\frac{\alpha'}{\ell} \sum_{j=1}^{\ell} H(A_j|B_j F)_\xi = -\alpha' h ,
\end{equation}
where the second inequality is strong subadditivity, since $Y_j$ contains $B_j$.

\paragraph{Conclusion.}
Subtracting \eqref{eq:bound_denominator} from \eqref{eq:bound_numerator} gives 
\begin{equation*}
    \log \frac{\norm{\zeta}_{(F:1,\,S:q,\,\bA:\alpha)}}{\norm{\xi}_{(F:1,\,\cV)}} \leq -\frac{\alpha'}{\ell}\log \ell + \frac{\alpha'}{\ell} \log |\bB| + \alpha'(\alpha - 1) D_\ell.
\end{equation*}
Subtracting \eqref{eq:bound_denominator} from \eqref{eq:bound_numerator_pinch} gives
\begin{equation*}
    \log \frac{\norm{\cP[\zeta]}_{(F:1,\,S:q,\,\bA:\alpha)}}{\norm{\xi}_{(F:1,\,\cV)}} \leq -\frac{\alpha'}{\ell}\log \ell + \alpha'(\alpha - 1) D_\ell.
\end{equation*}
Recalling that $\zeta = \cK[\xi]$, gives the claimed statements.
\end{proof}

\begin{lemma}[Raising an index] \label{lem:change_of_index}
Let $p \geq 1$ and $S$ be a quantum system of dimension $\abs{S}$. Then
\begin{equation*}
    \norm{\cI_S}_{\cb,\,(S:p)\to(S:1)} \leq 2^{p' \log \abs{S}}.
\end{equation*}
\end{lemma}

\begin{proof}
For $p = 1$ the statement is trivial. We may therefore assume that $p > 1$. By Fact~\ref{fact:cp}(a) let $\xi_{FS}\ge0$ with $\tr\xi=1$. Then $\norm{\cI_{F} \otimes \cI_{S}[\xi_{FS}]}_{(F:1,S:1)}=1$, and by Facts~\ref{fact:entropy} and~\ref{fact:cont}(a), $\norm{\xi_{FS}}_{(F:1,S:p)}=2^{-p' \Hup_p(S|F)_\xi} \ge 2^{-p' \log\abs{S}}$.
\end{proof}

\subsection{Proof of Theorem~\ref{thm:renyi_sampling}} \label{sec:sampling_proof}
We begin by bounding
\begin{equation}
\begin{aligned}
    2^{-\alpha' \Hup_{\alpha}(\bar{A}^k|S^k E)}
    =& \norm{\rho_{E S^k \bar{A}^k}}_{(E:1,\,S^k: 1,\,\bar{A}^k:\alpha)} \\
    =& \norm{\cI_{E} \otimes \cI_{S^k} \otimes \cI_{\bar{A}^k} [\rho_ {E S^k \bar{A}^k}]}_{(E:1,\,S^k: 1,\,\bar{A}^k: \alpha)} \\
    \leq& \norm{\cI_{S^k}}_{\cb,\,(S^k : q) \to (S^k : 1)} \norm{\rho_{E S^k \bar{A}^k}}_{(E:1,\,S^k:q,\,\bar{A}^k:\alpha)}.
\end{aligned}
\end{equation}
We note that by Lemma~\ref{lem:change_of_index} (with $p \leftarrow q$)
\begin{equation}
    \norm{\cI_{S^k}}_{\cb,(S^k : q) \to (S^k : 1)}  \leq 2^{q' \log \abs{S}^k} = 2^{\frac{k}{\ell} \alpha' \log (|\cB| \ell)}.
\end{equation}
By Fact~\ref{fact:cp} we have
\begin{equation}
\begin{aligned}
    \norm{\rho}_{(E:1,\,S^{k}:q,\,\bar{A}^{k}:\alpha)}
    \leq& \norm{\cK_{1}}_{\cb,\cV_1 \to (S_1:q,\bar{A}_1:\alpha)} \, \norm{\rho}_{(E:1,\,S_{2}^{k}:q,\,\cV_{1},\,\bar{A}_{2}^{k}:\alpha)} \\
    \leq& \ell^{-\alpha'/\ell} \  2^{\alpha'(\alpha - 1) D_{\ell} + \alpha'/\ell\,\log |\cB|} \, \norm{\rho}_{(E:1,\,S_{2}^{k}:q,\,\cV_{1},\,\bar{A}_{2}^{k}:\alpha)} \\
    \leq& \ell^{-\alpha'/\ell} \  2^{\alpha'(\alpha - 1) D_{\ell} + \alpha'/\ell\,\log |\cB|} \, \norm{\rho}_{(E:1,\,\cV_{1},S_{2}^{k}:q,\,\bar{A}_{2}^{k}:\alpha)} \\
\end{aligned}
\end{equation}
where the second inequality is Lemma~\ref{lem:sampling} and the third inequality is by Fact~\ref{fact:swap} (since $\cV_1$ only contains indices $1$ and $q$). Iterating this procedure for the remaining indices $i = 2, \ldots, k$ gives
\begin{equation}
    \norm{\rho}_{(E:1,\,S^k:q,\,\bar{A}^k:\alpha)} \leq \ell^{-\frac{k}{\ell} \alpha'} 2^{k \alpha'(\alpha - 1) D_{\ell} + k \frac{\alpha'}{\ell} \log |\cB|} \norm{\rho}_{(E:1,\,\cV^k)}.
\end{equation}
Finally, by Lemma~\ref{lem:raw} we have that
\begin{equation}
    \norm{\rho}_{(E:1, \cV^k)} \leq 2^{-\frac{1}{\ell} \alpha' \sum_{i,j} h_{ij}^{\alpha}}.
\end{equation}
Combining the various bounds, taking the logarithm, and dividing by $-\alpha'$ gives
\begin{equation*}
\begin{aligned}
    \Hup_{\alpha}(\bar{A}^k|S^k E)
    \geq& - \frac{1}{\alpha'} \left( \frac{k}{\ell} \alpha' \log(|\cB| \ell) - \frac{k}{\ell} \alpha' \log \ell + k\alpha'(\alpha - 1) D_{\ell} + k \frac{\alpha'}{\ell} \log |\cB| - \frac{1}{\ell} \, \alpha' \, \sum_{i,j} h_{ij}^{\alpha} \right) \\
    =& \frac{1}{\ell} \sum_{i,j} h_{ij}^{\alpha} - 2 \frac{k}{\ell} \log |\cB| - k (\alpha - 1) D_{\ell}
\end{aligned}
\end{equation*}
as advertised. 
If the registers $B_{i,j}$ are classical then we can replace $\cK_i$ by $\cP \circ \cK_i$ and use the second inequality in Lemma~\ref{lem:sampling} to get the improved leakage term.
\qed

\section{Sampled entropy accumulation} \label{sec:sampling_eat}

\begin{definition}[Testing channel] \label{def:testing_channel}
    We call a channel $\cT \colon A B \to A B C$ a \emph{testing channel} if it has the form
    \begin{equation*}
        \cT[X_{AB}] = \sum_{a,b} (\Pi_{A}^a \otimes \Pi_{B}^b) X_{AB} (\Pi_{A}^a \otimes \Pi_{B}^b) \otimes \ketbra{\textsc{ev}(a,b)}_{C},
    \end{equation*}
    where $\Pi_{A}^{a}$ and $\Pi_{B}^b$ are  orthogonal projectors and $\textsc{ev} \colon \cA \times \cB \to \cC$ is a (deterministic) function.
\end{definition}

\begin{definition}[Min-tradeoff function]
    Let $\cM \colon R \to R A B$ be a channel and $\cT \colon A B \to A B C$ a testing channel (Definition~\ref{def:testing_channel}). An affine function $f \colon \mathbb{P}_{\cC} \to \mathbb{R}$ is a \emph{min-tradeoff function for $\cM$ and $\cT$} if
    \begin{equation*}
        f(p) \leq \inf_{\omega \in \Sigma(p)} H(A|B F)_{\cM[\omega]} \qquad \text{for all } p \in \mathbb{P}_{\cC},
    \end{equation*}
    where $\Sigma(p) \coloneqq \{ \omega_{RF} : (\cT \circ \cM [\omega])_{C} = p \}$. It is a min-tradeoff function for a family of channels if it is one for each member.
\end{definition}

\begin{definition}[Min, Max]
    Let $f \colon \mathbb{P}_{\cC} \to \mathbb{R}$ be an affine function. Define
    \begin{equation}
    \begin{aligned}
        \Min{f} =& \min_{q \in \mathbb{P}_{\cC}} f(q), \qquad \Max{f} =& \max_{q \in \mathbb{P}_{\cC}} f(q).
    \end{aligned}
    \end{equation}
\end{definition}

\begin{definition}[Frequency distribution]
    Let $\cC$ be a finite set and $c^n \in \cC^n$. We define the frequency of $c^n$, denoted by $\mathrm{freq}(c^n) \in \mathbb{P}_{\cC}$, as the distribution
    \begin{equation}
        \mathrm{freq}(c^n)(c') = \frac{|\{ i : c_i = c'\}|}{n} \qquad \forall c' \in \cC.
    \end{equation}
\end{definition}

\begin{theorem}[Sampled entropy accumulation] \label{thm:sampling_eat}
    For $i \in [k]$ and $j \in [\ell]$ let $\cM_{i,j} \colon R \to R A_{i,j} B_{i,j}$ be arbitrary quantum channels where $A_{i,j}$ have common alphabet $\cA$ and $B_{i,j}$ are classical registers with common alphabet $\cB$. Let $\cT_{i,j} \colon A_{i,j} B_{i,j} \to A_{i,j} B_{i,j} C_{i,j}$ be testing channels with common alphabet $\cC$, whose projectors $\Pi_{B}^{b}$ are diagonal in the classical basis of $B_{i,j}$, and let $f \colon \mathbb{P}_{\cC} \to \mathbb{R}$ be a min-tradeoff function for $\cM_{i,j}$ and $\cT_{i,j}$.
    We write $A_i = A_{i,1} \cdots A_{i,\ell}$ and analogously for $B_i$ and $C_i$. Denote by $\cM_i \colon R \to R A_i B_i$ the output of block $i$, that is, $\cM_{i} = \cM_{i,\ell} \circ \ldots \circ \cM_{i,1}$ and analogously for $\cT_{i} \colon A_i B_i \to A_i B_i C_i$. \\

    Let $\cK_i \colon A_i B_i C_i \to \bar{A}_i \bar{B}_i \bar{C}_i W_i$ be the channel which selects an index $W_i \in [\ell]$ uniformly at random and then outputs $\bar{A}_{i} = A_{i,W_i}$, $\bar{B}_i = B_{i,W_i}$, and $\bar{C}_i = C_{i, W_i}$.
    Let $\rho^{(0)}_{R E}$ be a quantum state and define $\rho^{\mathrm{out}} = (\cK_{k} \circ \cT_{k} \circ \cM_{k}) \circ \ldots \circ (\cK_{1} \circ \cT_{1} \circ \cM_{1})[\rho^{(0)}]$.
    Then for every $\alpha>1$ and $\Omega\subseteq\cC^k$ with $\mathrm{Pr}[\Omega] > 0$,
    \begin{equation*}
    \begin{aligned}
        \Hup_{\alpha}(\bar{A}^k|\bar{B}^k W^k E)_{\rho^{\mathrm{out}}_{|\Omega}} 
        \,\geq\,& k \left[ \min_{\bar{c}^k \in \Omega} f(\mathrm{freq}(\bar{c}^k)) - \frac{1}{\ell} \log |\cB| \right]
        - k (\alpha - 1) V_{\ell} - \frac{\alpha}{\alpha - 1} \log \frac{1}{\mathrm{Pr}[\Omega]},
    \end{aligned}
    \end{equation*}
    where
    \begin{equation*}
        V_{\ell} = 2 \ln(2) \log^2(2 |\cA|2^{\Delta_f}) + \frac{\ln 2}{\ell} \log^2(2\ell |\cA||\cB|2^{\Delta_f}),
        \qquad \Delta_f=\lceil\Max{f}-\Min{f}\rceil.
    \end{equation*}
\end{theorem}
\begin{remark}[Second order]
    The second-order term in Theorem~\ref{thm:sampling_eat} is far from optimal and tighter methods for incorporating statistics into entropy accumulation statements are known \cite{Dupuis_2019, Arqand_2024}. We keep the looser bound above for two reasons: First, it simplifies the proof. Second, part of the penalty term comes from the use of continuity in the proof of Lemma~\ref{lem:sampling}. Since this comes from evaluating a completely bounded norm, this seems challenging to improve.
\end{remark}

The proof of the theorem closely follows the proof of prior EAT-like statements \cite{Dupuis_2020, Dupuis_2019, Metger_2022}. The main difference is that we use Theorem~\ref{thm:renyi_sampling} instead of Rényi chain rules as in \cite{Dupuis_2020, Metger_2022}.
Before proceeding to the proof, we state the following useful lemma from \cite{Metger_2022} (which was already implicit in \cite{Dupuis_2020}).
\begin{lemma}[{\cite[Lemma 4.5]{Metger_2022}}] \label{lem:cond_chain_rule}
    Let $\rho_{CADE}$ be a state of the form
    \begin{equation*}
        \rho_{CADE} = \sum_{c \in \Omega} \ketbra{c} \otimes \rho_{AE \land c} \otimes \rho_{D|c},
    \end{equation*}
    where $\Omega \subseteq \cC$. Then for $\alpha > 1$
    \begin{equation*}
        \Hup_{\alpha}(AC|E)_{\rho} \geq \Hup_{\alpha}(ACD|E)_{\rho} - \max_{c \in \Omega} H_{\alpha}(D)_{\rho_{|c}}.
    \end{equation*}
\end{lemma}

We are now ready to prove Theorem~\ref{thm:sampling_eat}.
\begin{proof}[Proof of Theorem~\ref{thm:sampling_eat}]
We begin by noting that $\bar{C}_{i}$ is constructed from $\bar{A}_{i}$, $\bar{B}_i$, and $W_i$ using the testing channel which reads the value of $W_i$ and then applies $\cT_{i, w_i}$. Hence, we have that (\cite[Lemma B.7]{Dupuis_2020})
\begin{equation}
    \Hup_{\alpha}(\bar{A}^k|\bar{B}^k W^k E)_{\rho^{\mathrm{out}}_{|\Omega}} = \Hup_{\alpha}(\bar{A}^k \bar{C}^k|\bar{B}^k W^k E)_{\rho^{\mathrm{out}}_{|\Omega}}.
\end{equation}
For each $c \in \cC$ define $\tau^{c}_{D}$ to be a state such that
\begin{equation}
    H(D)_{\tau^{c}} = \Max{f} - f(\delta_{c}),
\end{equation}
where $\delta_{c}$ denotes the distribution with all the weight on $c \in \cC$. Such a state clearly exists if $|D| = \lceil 2^{\Max{f} - \Min{f}} \rceil$.
Let $\cD_i: \bar{C}_i \to \bar{C}_i \bar{D}_i$ be the channel which reads the value of $\bar{C}_i$ and outputs $\tau^{c_i}$. Furthermore, we extend $\rho^{\mathrm{out}}$ to the registers $\bar{D}^k$ by applying $\cD_{k} \circ \ldots \circ \cD_{1}$ to $\rho^{\mathrm{out}}_{\bar{A}^k \bar{B}^k \bar{C}^k W^k E}$.
By Lemma~\ref{lem:cond_chain_rule} we have that
\begin{equation}
    \Hup_{\alpha}(\bar{A}^k \bar{C}^k|\bar{B}^k W^k E)_{\rho^{\mathrm{out}}_{|\Omega}} \geq \Hup_{\alpha}(\bar{A}^k \bar{C}^k \bar{D}^k|\bar{B}^k W^k E)_{\rho^{\mathrm{out}}_{|\Omega}} - \max_{\bar{c}^k \in \Omega} H_{\alpha}(\bar{D}^k)_{\rho_{|\bar{c}^k}}.
\end{equation}

The second term can be bound by
\begin{equation*}
    H_{\alpha}(\bar{D}^k)_{\rho_{|\bar{c}^k}} = \sum_{i=1}^{k} H_{\alpha}(\bar{D}_i)_{\tau^{\bar{c}_i}} \leq \sum_{i=1}^{k} H(\bar{D}_i)_{\tau^{\bar{c}_i}} = \sum_{i=1}^{k} [ \Max{f} - f(\delta_{\bar{c}_i}) ] = k\, \Max{f} - k f(\mathrm{freq}(\bar{c}^k)),
\end{equation*}
where in the last equality we used that $f$ is affine.

For the first term, we have by \cite[Lemma B.5]{Dupuis_2020} that
\begin{equation}
     \Hup_{\alpha}(\bar{A}^k \bar{C}^k \bar{D}^k|\bar{B}^k W^k E)_{\rho^{\mathrm{out}}_{|\Omega}}
     \geq \Hup_{\alpha}(\bar{A}^k \bar{D}^k|\bar{B}^k W^k E)_{\rho^{\mathrm{out}}} - \frac{\alpha}{\alpha - 1} \log \frac{1}{\mathrm{Pr}[\Omega]},
\end{equation}
where we also used that discarding the classical registers $\bar{C}^k$ only decreases the entropy. Let us denote by $\cD_{i,j} \colon C_{i,j} \to C_{i,j} D_{i,j}$ the channel which reads $C_{i,j}$ and produces the state $\tau^{c_{i,j}}$. Denote $\hat{\cM}_{i,j} \coloneqq \cD_{i,j} \circ \cT_{i,j} \circ \cM_{i,j}$ and $\hat{\cM}_i = \hat{\cM}_{i,\ell} \circ \ldots \hat{\cM}_{i,1}$. The marginal of $\rho^{\mathrm{out}}$ on $\bar{A}^k \bar{D}^k \bar{B}^k W^k E$ can be produced as $(\hat{\cK}_{k} \circ \hat{\cM}_{k}) \circ \ldots \circ (\hat{\cK}_{1} \circ \hat{\cM}_{1})[\rho^{(0)}]$ where $\hat{\cK}_i$ is the channel which randomly samples $A_{i} D_{i}$ and $B_{i}$.
Hence, by Theorem~\ref{thm:renyi_sampling} and Remark~\ref{rem:classical_B} we have 
\begin{equation*}
     \Hup_{\alpha}(\bar{A}^k \bar{D}^k|\bar{B}^k W^k E)_{\rho^{\mathrm{out}}} \geq \frac{1}{\ell} \sum_{i,j} \inf_{\omega_{RF}} \Hup_{\alpha}(A_{i,j} D_{i,j}|B_{i,j} F)_{\hat{\cM}_{i,j}[\omega]} - \frac{k}{\ell} \log \abs{\cB} - k (\alpha - 1) D_{\ell}(\abs{AD}, \abs{\cB}).
\end{equation*}
Continuity of the Rényi entropy (Fact~\ref{fact:cont}~(b)) gives
\begin{equation}
    \Hup_{\alpha}(A_{i,j} D_{i,j}|B_{i,j} F)_{\hat{\cM}_{i,j}[\omega]} \geq H(A_{i,j} D_{i,j}|B_{i,j} F)_{\hat{\cM}_{i,j}[\omega]} - (\alpha - 1) L_{|AD|}.
\end{equation}
We compute
\begin{equation}
\begin{aligned}
    H(A_{i,j} D_{i,j}|B_{i,j} F)_{\hat{\cM}_{i,j}[\omega]}
    =& H(A_{i,j} C_{i,j} D_{i,j}|B_{i,j} F)_{\hat{\cM}_{i,j}[\omega]} \\
    =& H(A_{i,j} C_{i,j}|B_{i,j} F)_{\hat{\cM}_{i,j}[\omega]} + H(D_{i,j}|C_{i,j})_{\hat{\cM}_{i,j}[\omega]} \\
    \geq& H(A_{i,j}|B_{i,j} F)_{\cM_{i,j}[\omega]} + \sum_{c} p(c) H(D_{i,j})_{\tau_{|c}} \\
    =& H(A_{i,j}|B_{i,j} F)_{\cM_{i,j}[\omega]} + \sum_{c} p(c) (\Max{f} - f(\delta_c)) \\
    =& H(A_{i,j}|B_{i,j} F)_{\cM_{i,j}[\omega]} + \Max{f} - f(p) \\
    \geq& \Max{f}
\end{aligned}
\end{equation}
where for the last line we used that by definition $f(p) \leq H(A_{i,j}|B_{i,j} F)_{\cM_{i,j}[\omega]}$.
Since $|D|\le 2^{\Delta_f}$ and $L_{|A|}$ is increasing in $|A|$, the two continuity terms satisfy
\[
    D_\ell(|AD|,|\cB|)+L_{|AD|}
    =2L_{|AD|}+\frac{1}{\ell}L_{\ell|AD||\cB|}\le V_\ell.
\]
Combining the bounds gives the claimed result.
\end{proof}

\section{Security of generic DI-QKD protocols} \label{sec:DI-QKD_security}
One of the leading techniques for security proofs of DI-QKD protocols is the entropy accumulation theorem (EAT) \cite{Dupuis_2020,Dupuis_2019,Arnon_Friedman_2019,Metger_2022}. The basic idea is to model the protocol as a sequence of channels. If the channels satisfy some non-leakage conditions (e.g. the Markov-chain assumption in \cite{Dupuis_2020} and the non-signalling condition in \cite{Metger_2022}), then it can be shown that the entropy of the sequence of channels decomposes into the entropies of the individual channels. The goal of this section is to devise a security proof which does not rely on any Markov-chain or non-signalling assumption. This is what will allow us to prove the security of the DI-QKD protocol with random post-selection (see Section~\ref{sec:RPS_DIQKD_security}).

\subsection{Preliminaries on QKD security}
In this section we summarize some crucial definitions and results regarding the security of QKD protocols. We begin by stating the standard security notions used in QKD~\cite{Portmann_2022, Ferradini_2025}.
\begin{definition}[Correctness]
    Let $\varepsilon \in [0, 1]$. We say a protocol is \emph{$\varepsilon$-correct} if
    \begin{equation}
        \Pr[K_A \neq K_B \land \mathrm{accept}] \leq \varepsilon,
    \end{equation}
    where $K_A$ and $K_B$ denote random variables representing Alice and Bob's keys.
\end{definition}

\begin{definition}[Secrecy]
    Let $\varepsilon \in [0, 1]$. We say that a protocol is \emph{$\varepsilon$-secret} if
    \begin{equation}
        \Pr[\Omega] \cdot \frac{1}{2} \norm{\rho_{K_{A} E|\Omega} - \omega_{K_A} \otimes \rho_{E|\Omega}}_1 \leq \varepsilon,
    \end{equation}
    where $\omega_{K_A}$ denotes the maximally mixed state and $\Omega$ is the event of the protocol not aborting. In the expression above, the state $\rho_{K_A E}$ is the state at the end of the protocol and $E$ includes all information (quantum or classical) available to the eavesdropper.
\end{definition}
Intuitively, the definition above guarantees that, except with probability $2 \varepsilon$, Alice obtains a perfectly secret key~\cite{Ferradini_2025}. 

\begin{definition}[2-universal hash function]
    Let $\cX$ and $\cY$ be two finite alphabets. Let $\cF$ be a set of functions from $\cX$ to $\cY$ and $p$ be a distribution over $g \in \cF$. We call $\cF$ and $p$ \emph{2-universal}\footnote{Sometimes 2-universality is defined as $\Pr[g(x) = g(x')] \leq \frac{1}{|\cY|}$. We use the more restrictive definition with equality which is the one used in \cite{Dupuis_2022}.} if for all $x \neq x'$
    \begin{equation}
        \Pr[g(x) = g(x')] = \frac{1}{|\cY|},
    \end{equation}
    where $g$ is chosen randomly according to the probability distribution $p(g)$.
\end{definition}

As is common in QKD security proofs, we will relate the secrecy condition to an entropic inequality. In particular, we will need the following Rényi version of the leftover hashing lemma.

\begin{lemma}[{Rényi leftover hashing~\cite[Theorem 8]{Dupuis_2022}}] \label{lem:renyi_hashing}
    Let $\cX$ be a finite alphabet and $\cF$ be a set of 2-universal hash functions from $\cX$ to $\cZ$. Then for any cq state $\tau_{XE}$ and any $\alpha \in (1, 2]$
    \begin{equation}
        \frac{1}{2} \norm{\rho_{ZFE} - \omega_{Z} \otimes \rho_{FE}}_{1} \leq 2^{\frac{\alpha - 1}{\alpha} (\log|\cZ| - \Hup_{\alpha}(X|E)_{\tau} - 2)},
    \end{equation}
    where $\omega_Z$ is a maximally mixed state and $\rho_{ZFE} = \sum_{g \in \cF} p(g) \ketbra{g}_{F} \otimes g_{Z|X}[\tau_{X E}]$.
\end{lemma}

\subsection{Protocol definition} \label{sec:protocol}

\newcommand{\cmark}{\text{\ding{51}}}
\newcommand{\xmark}{\text{\ding{55}}}

\begin{protocolbox}{Generic DI-QKD protocol}
    \textbf{Protocol parameters:}

    \def\arraystretch{1.1}
    \begin{tabular}{rcl}
        $k \in \mathbb{N}$ & : & Number of blocks \\
        $\ell \in \mathbb{N}$ & : & Size of a single block \\
        $\cM_{i,j}\colon R_A \to R_A U$ & : & Instrument describing a single protocol round for Alice \\
        $\cN_{i,j}\colon R_B \to R_B V$ & : & Instrument describing a single protocol round for Bob \\
        $\textsc{pd} \colon \cU \times \cV \to \cI$ & : & Transcript of the public discussion \\
        $\textsc{rk}^{A} \colon \cU \times \cI \to \cK $ & : & Alice's raw-key map \\
        $\textsc{rk}^{B} \colon \cV \times \cI \to \cK $ & : & Bob's raw-key map \\
        $\textsc{ev} \colon \cK \times \cI \to \cC$ & : & Function evaluating a single round \\
        $f \colon \mathbb{P}_{\cC} \to \mathbb{R}$ & : & Min-tradeoff function for $\textsc{rk}^A \circ \textsc{pd} \circ (\cM_{i,j} \otimes \cN_{i,j})$ \\
        $h_{\mathrm{thr}} \in \mathbb{R}$ & : & Entropy threshold \\
        $\mathrm{leak}_{\textsc{ec}}$ & : & Number of error-correction bits \\
        $\varepsilon_{\textsc{kv}}$ & : & Error probability of key validation \\
        $\ell_{\mathrm{key}} \in \mathbb{N}$ & : & Final key length \\
    \end{tabular}
    \tcbline 
    \begin{enumerate}[itemsep=6pt]
        \item For $i \in [k]$ and $j \in [\ell]$:
        \begin{enumerate}[itemsep=4pt]
            \item Alice applies the channel $\cM_{i,j}$ to obtain $U_{i,j} \in \cU$. Bob applies the channel $\cN_{i,j}$ to obtain $V_{i,j} \in \cV$.
        \end{enumerate}
        \item For each $i \in [k]$:
        \begin{enumerate}[itemsep=4pt]
            \item Alice picks $W_i \in [\ell]$ uniformly at random. She communicates $W_i$ to Bob over the authenticated public channel. Alice sets $\bar{U}_i = U_{i,W_i}$ and Bob sets $\bar{V}_i = V_{i,W_i}$.
            \item Alice and Bob communicate publicly, a transcript of which is given by $\bar{I}_i = \textsc{pd}(\bar{U}_i, \bar{V}_i)$.
            \item Alice sets $\bar{K}_i = \textsc{rk}^A(\bar{U}_i, \bar{I}_i)$. Similarly, Bob sets $\bar{K}'_i = \textsc{rk}^{B}(\bar{V}_i, \bar{I}_i)$.
            \item Alice sets $\bar{C}_i = \textsc{ev}(\bar{K}_{i}, \bar{I}_i)$.
        \end{enumerate}
        \item Alice computes $h_{\mathrm{obs}} = f(\mathrm{freq}(\bar{c}^k))$. If $h_{\mathrm{obs}} < h_{\mathrm{thr}}$ then Alice and Bob abort the protocol.
        \item Alice and Bob perform error correction by communicating at most $\mathrm{leak}_{\textsc{ec}}$ bits of information, in which Bob updates $\bar{K}'^k$ to his guess of $\bar{K}^k$. Alice picks a 2-universal hash function $h_{\textsc{kv}}$ producing $\lceil \log 1/\varepsilon_{\textsc{kv}} \rceil$ bits. She sends $h_{\textsc{kv}}(\bar{K}^k)$ and $h_{\textsc{kv}}$ to Bob. Bob applies $h_{\textsc{kv}}$ to $\bar{K}'^k$. If $h_{\textsc{kv}}(\bar{K}'^k) \neq h_{\textsc{kv}}(\bar{K}^k)$ then Alice and Bob abort the protocol.
        \item Alice and Bob perform privacy amplification using a 2-universal hash function hashing to $\ell_{\mathrm{key}}$-bit strings.
    \end{enumerate}
\end{protocolbox}

In the device-independent setting the instruments $\cM_{i,j}$ and $\cN_{i,j}$ are not known. The function $f$ is then required to be a min-tradeoff function for all instruments that the devices may implement. Throughout the security analysis we will assume that all quantum systems are of arbitrary but finite dimension.\footnote{The security statement extends to systems $R_A$, $R_B$ and $E$ with infinite-dimensional separable Hilbert spaces. Indeed, truncating these to finite-dimensional subspaces yields devices to which our analysis applies, with bounds that do not depend on the dimension. The final state of the protocol then converges in trace distance as the subspaces grow, so that $\varepsilon_{\mathrm{sec}}$-secrecy remains valid in this limit.}

\begin{remark}
    The protocol above assumes that all the entanglement is distributed in the beginning and stored in the memory registers $R_A$ and $R_B$. In practice one would like to distribute a new entangled pair in every round. This can still be modelled in the above protocol provided that all the announcements are delayed until after the measurements are finished (see, for example, \cite{Arnon_Friedman_2019}).
\end{remark}

\subsection{Security analysis}

\begin{theorem} \label{thm:DI-QKD_security}
    Let $\varepsilon_{\mathrm{sec}} \in (0, 1)$. If the protocol parameters are chosen such that
    \begin{equation} \label{eq:l_key}
        \ell_{\mathrm{key}} \leq k \left( h_{\mathrm{thr}} - \frac{1}{\ell} \log |\cI| \right) - \mathrm{leak}_{\textsc{ec}} -  \left\lceil \log \frac{1}{\varepsilon_{\textsc{kv}}} \right \rceil - 2\cdot\sqrt{2 k V_{\ell} \log \frac{1}{\varepsilon_{\mathrm{sec}}}} + 2
    \end{equation}
    then the protocol is $\varepsilon_{\mathrm{sec}}$-secret. The protocol is always $\varepsilon_{\textsc{kv}}$-correct. The constant $V_{\ell}$ is as in Theorem~\ref{thm:sampling_eat} with $\cA = \cK$ and $\cB = \cI$.
\end{theorem}
\begin{proof}
    The $\varepsilon_{\textsc{kv}}$-correctness follows immediately from the 2-universality in the key-validation step. We now show $\varepsilon_{\mathrm{sec}}$-secrecy.
    Let $M$ be a register containing a copy of the error-correction transcript and of the hash value $h_{\textsc{kv}}(\bar{K}^k)$, and $H_{\textsc{kv}}$ be a register containing the choice of hash function used in key validation. Let $E$ be the quantum side information held by the adversary at the end of the protocol, $\Omega$ be the event that the protocol does not abort, and $\rho$ be the state at the end of the protocol. Let $Z$ be Alice's final key $K_A$ and $F$ the hash function chosen for privacy amplification. By Lemma~\ref{lem:renyi_hashing} we have that for any $\alpha \in (1, 2]$
    \begin{equation} \label{eq:lh_bound}
    \begin{aligned}
        & \Pr[\Omega] \cdot \frac{1}{2} \norm{\rho_{Z F \bar{I}^k W^k M H_{\textsc{kv}} E|\Omega} - \omega_{Z} \otimes \rho_{F \bar{I}^k W^k M H_{\textsc{kv}} E|\Omega}}_1 \\
        \leq& \Pr[\Omega] \cdot 2^{\frac{\alpha - 1}{\alpha}(\ell_{\mathrm{key}} - \Hup_{\alpha}(\bar{K}^k|\bar{I}^k W^k M H_{\textsc{kv}} E)_{\rho_{|\Omega}} - 2)}.
    \end{aligned}
    \end{equation}
    Using~\cite[Eq. (5.94)]{Tomamichel_2016} we can bound
    \begin{align*}
        \Hup_{\alpha}(\bar{K}^k|\bar{I}^k W^k M H_{\textsc{kv}} E)_{\rho_{|\Omega}}
        \geq& \Hup_{\alpha}(\bar{K}^k|\bar{I}^k W^k H_{\textsc{kv}} E)_{\rho_{|\Omega}} - \log|M| \\
        \geq& \Hup_{\alpha}(\bar{K}^k|\bar{I}^k W^k H_{\textsc{kv}} E)_{\rho_{|\Omega}} - \mathrm{leak}_{\textsc{ec}} - \left\lceil \log \frac{1}{\varepsilon_{\textsc{kv}}} \right\rceil,
    \end{align*}
    where we used that by assumption at most $\mathrm{leak}_{\textsc{ec}}$ bits are leaked during error correction. Let us denote by $\Omega_{\textsc{pe}}$ and $\Omega_{\textsc{kv}}$ the events that the parameter estimation and key-validation step passed respectively. Then $\Omega = \Omega_{\textsc{pe}} \cap \Omega_{\textsc{kv}}$ and hence by \cite[Lemma B.5]{Dupuis_2020}
    \begin{equation} \label{eq:ent_no_ev}
        \Hup_{\alpha}(\bar{K}^k|\bar{I}^k W^k H_{\textsc{kv}} E)_{\rho_{|\Omega}} \geq \Hup_{\alpha}(\bar{K}^k|\bar{I}^k W^k E)_{\rho_{|\Omega_{\textsc{pe}}}} - \frac{\alpha}{\alpha - 1} \log \frac{1}{\Pr[\Omega_{\textsc{kv}}|\Omega_{\textsc{pe}}]},
    \end{equation}
    where we used that conditioned only on $\Omega_{\textsc{pe}}$ the register $H_{\textsc{kv}}$ is independent from all the others.

    We can now apply Theorem~\ref{thm:sampling_eat} to the channels $\tilde{\cM}_{i,j} \coloneqq \textsc{rk}^{A} \circ \textsc{pd} \circ  (\cM_{i,j} \otimes \cN_{i,j})$ and $\cT_{i,j} \coloneqq \textsc{ev}$ to obtain
    \begin{equation*}
        \Hup_{\alpha}(\bar{K}^k|\bar{I}^k W^k E)_{\rho_{|\Omega_{\textsc{pe}}}} \geq k \left[ \min_{\bar{c}^k \in \Omega_{\textsc{pe}}} f(\mathrm{freq}(\bar{c}^k)) - \frac{1}{\ell} \log |\cI| \right] - k(\alpha - 1) V_{\ell} - \frac{\alpha}{\alpha - 1} \log \frac{1}{\Pr[\Omega_{\textsc{pe}}]}.
    \end{equation*}
    Recall that $\Omega_{\textsc{pe}}$ is defined by the condition that $f(\mathrm{freq}(\bar{c}^k)) \geq h_{\mathrm{thr}}$ for all $\bar{c}^k \in \Omega_{\textsc{pe}}$. Writing $\alpha'=(\alpha-1)/\alpha$, we have $\alpha-1\le 2\alpha'$ for $1<\alpha\le2$. Substituting into \eqref{eq:ent_no_ev} gives 
    \begin{equation}
        \Hup_{\alpha}(\bar{K}^k|\bar{I}^k W^k H_{\textsc{kv}} E)_{\rho_{|\Omega}} \geq k h_{\mathrm{thr}} - \frac{k}{\ell} \log |\cI| - 2\alpha' k V_{\ell} - \frac{1}{\alpha'} \, \log \frac{1}{\Pr[\Omega]},
    \end{equation}
    where we used that $\Pr[\Omega_{\textsc{kv}}|\Omega_{\textsc{pe}}] \cdot \Pr[\Omega_{\textsc{pe}}] = \Pr[\Omega]$.  We now choose $\alpha' = \sqrt{\frac{\log \varepsilon_{\mathrm{sec}}^{-1}}{2 k V_{\ell}}}$.\footnote{It is easily checked that if $\alpha' > \tfrac{1}{2}$ then the RHS of \eqref{eq:l_key} becomes negative (unless $h_{\mathrm{thr}} > \Max{f}$ in which case the protocol always aborts). Hence we may assume that $\alpha' \leq \tfrac{1}{2}$ which implies $\alpha \leq 2$.}
    Using the expression for $\ell_{\mathrm{key}}$ in \eqref{eq:l_key} and the previous bound gives
    \begin{equation}
        \ell_{\mathrm{key}} - \Hup_{\alpha}(\bar{K}^k|\bar{I}^k W^k M H_{\textsc{kv}} E)_{\rho_{|\Omega}} - 2 \leq -\sqrt{2 k V_{\ell} \log \frac{1}{\varepsilon_{\mathrm{sec}}}} + \frac{1}{\alpha'}\,\log \frac{1}{\Pr[\Omega]}
    \end{equation}
    and hence
    \begin{equation}
        \Pr[\Omega] \cdot 2^{\alpha' (\ell_{\mathrm{key}} - \Hup_{\alpha}(\bar{K}^k|\bar{I}^k W^k M  H_{\textsc{kv}} E)_{\rho_{|\Omega}} - 2)}
        \leq 2^{-\alpha' \sqrt{2 k V_{\ell} \log \frac{1}{\varepsilon_{\mathrm{sec}}}}}
        = \varepsilon_{\mathrm{sec}}
    \end{equation}
    as claimed.
\end{proof}

\begin{corollary}[Asymptotic key rate] \label{cor:asymptotic_rate}
     Let $r_{\infty} = \lim_{k \to \infty} \frac{\ell_{\mathrm{key}}}{k \ell}$ be the asymptotic key rate. Let us denote by $r_{\infty}^{\mathrm{iid}}$ the key rate against collective attacks (i.e. identical channels $\cM_{i,j}$ and $\cN_{i,j}$ without memory). If $0 < r_{\infty}^{\mathrm{iid}} \leq 8 \log |\cI|$, then
     \begin{equation*}
         r_{\infty} \geq \frac{1}{16 \log |\cI|} \big(r_{\infty}^{\mathrm{iid}}\big)^2.
     \end{equation*}
     In particular, if $r_{\infty}^\mathrm{iid} > 0$ then also $r_{\infty} > 0$.
\end{corollary}
We note that if $r_{\infty}^{\mathrm{iid}} > 8 \log|\cI|$ then we have that $r_{\infty} > \frac{7}{8} r_{\infty}^{\mathrm{iid}}$. Hence, the range for $r_{\infty}^\mathrm{iid}$ stated in Corollary~\ref{cor:asymptotic_rate} is the one of interest.
\begin{proof}
    As the key rate against collective attacks we take the Devetak--Winter rate~\cite{Devetak_2005}
    \begin{equation}
        r_{\infty}^{\mathrm{iid}} = \inf_{\omega \in \Sigma(p_{\mathrm{hon}})} H(K|I E)_{\tilde{\cM}[\omega]} - H(K|I B),
    \end{equation}
    where $p_{\mathrm{hon}}$ are the honest statistics, that is, the distribution of $\bar{C}_i$ when all parties are honest, and $B$ includes any information available to Bob during error correction (which may be strictly more than what is already included in $V$ of the generic DI-QKD protocol). Here and below, the infimum ranges over all channels $\tilde{\cM} = \textsc{rk}^{A} \circ \textsc{pd} \circ (\cM \otimes \cN)$ that describe a single round of the protocol for some device, and over all input states $\omega$ with statistics $p_{\mathrm{hon}}$.

    Next, let us evaluate the asymptotic limit of Theorem~\ref{thm:DI-QKD_security}. First, we note that by \cite[Theorem 1]{Renes_2012} we can choose
    \begin{equation}
        \mathrm{leak}_{\textsc{ec}} \leq H_{\max}^{\varepsilon_s}(\bar{K}^k|\bar{I}^k W^k \bar{B}^k) + 2 \log \frac{1}{\varepsilon_{\textsc{ec}} - \varepsilon_s} + 4,
    \end{equation}
    where $\varepsilon_{\textsc{ec}}$ denotes the error probability of the error-correction procedure and $\bar{B}_i$ are Bob's sampled registers. Since the honest implementation is iid, we can apply the asymptotic equipartition theorem \cite{Tomamichel_2009} to bound
    \begin{equation}
        H_{\max}^{\varepsilon_s}(\bar{K}^k|\bar{I}^k \bar{B}^k W^k) \leq k \cdot H(\bar{K}|\bar{I} W \bar{B}) + \mathcal{O}(\sqrt{k}).
    \end{equation}
    Furthermore
    \begin{equation}
        H(\bar{K}|\bar{I} \bar{B} W) = \sum_{j \in [\ell]} \frac{1}{\ell} H(\bar{K}|\bar{I} \bar{B}, W=j) = H(K|I B)
    \end{equation}
    which again holds since the honest implementation is iid. Next, we note that in the asymptotic limit $k \to \infty$ we can choose the min-tradeoff function such that $f(p_{\mathrm{hon}}) = \inf_{\omega \in \Sigma(p_{\mathrm{hon}})} H(K|I E)_{\tilde{\cM}[\omega]}$ and $h_{\mathrm{thr}} = f(p_{\mathrm{hon}})$.\footnote{Such an $f$ exists if the honest statistics $p_{\mathrm{hon}}$ lie in the relative interior of the set of achievable statistics, since the infimum is a convex function of the statistics and thus has an affine lower bound that is tight at $p_{\mathrm{hon}}$. If $p_{\mathrm{hon}}$ lies on the boundary of this set, $f(p_{\mathrm{hon}})$ may be strictly smaller than the infimum for every min-tradeoff function~$f$. The corollary then holds with the infimum in the definition of $r_{\infty}^{\mathrm{iid}}$ replaced by $f(p_{\mathrm{hon}})$, that is, by the entropy that $f$ certifies for the honest statistics.} Inserting this into \eqref{eq:l_key} and taking $k \to \infty$ gives
    \begin{equation} \label{eq:asymptotic_rate}
        r_{\infty} = \frac{1}{\ell} \lim_{k \to \infty} \frac{\ell_{\mathrm{key}}}{k}
        \geq \frac{1}{\ell} \Big( \inf_{\omega \in \Sigma(p_{\mathrm{hon}})} H(K|I E)_{\tilde{\cM}[\omega]} - H(K|I B) - \frac{1}{\ell} \log|\cI| \Big) = \frac{1}{\ell} r_{\infty}^{\mathrm{iid}} - \frac{1}{\ell^2} \log|\cI|.
    \end{equation}
    We now choose $\ell$ in \eqref{eq:asymptotic_rate} as $\ell = \left\lceil \frac{4 \log |\cI|}{r_{\infty}^{\mathrm{iid}}} \right\rceil$. Using $\frac{1}{2 x} \leq \frac{1}{\lceil x \rceil} \leq \frac{1}{x}$ (which holds for all $x \geq \frac{1}{2}$) we obtain
    \begin{equation}
        r_{\infty} \geq \frac{(r_{\infty}^{\mathrm{iid}})^2}{8 \log|\cI|} - \frac{(r_{\infty}^{\mathrm{iid}})^2}{16 \log|\cI|} = \frac{1}{16 \log|\cI|} (r_{\infty}^\mathrm{iid})^2
    \end{equation}
    which is the claimed statement.
\end{proof}

\subsection{DI-QKD with random post-selection} \label{sec:RPS_DIQKD_security}
Due to their high repetition rates and relative ease of implementation, photonic experiments are attractive candidates for DI-QKD implementations.
The main source of noise in such experiments are losses occurring during transmission and detection. In standard non-DI QKD implementations, losses are usually unproblematic since lost signals can be simply discarded. Unfortunately, to avoid the detection loophole in DI-QKD, one cannot simply discard the rounds in which no detection occurred.
Rather, one must also assign a measurement outcome (say $A = 1$ for Alice and $B = 1$ for Bob) to non-detection events. This significantly diminishes the entropy in the measurement outcomes while still imposing high error-correction costs. 

One way to mitigate this issue is to randomly discard rounds where $A = 1$ or $B = 1$ which is the main idea behind DI-QKD with random post-selection (RPS DI-QKD)~\cite{Xu_2022}. More concretely, in~\cite{Xu_2022} it is shown that this additional post-selection step allows one to extract a key as long as Alice and Bob's local detection efficiency $\eta$ is above $\approx 68.5\%$.
Unfortunately, the discard information depends on the measurement outcomes (rounds with $A = B = 0$ are never discarded) and can therefore be correlated with the device's internal memory. This breaks the Markov-chain assumption central to many security proofs of DI-QKD~\cite{Dupuis_2020, Arnon_Friedman_2019}. Even worse, the problem here is not merely theoretical but can be exploited to compromise the security of RPS DI-QKD~\cite {Sandfuchs_2023}. In this section we show that, using the sampled EAT (Theorem~\ref{thm:sampling_eat}), we can nevertheless prove the security of RPS DI-QKD at the cost of decreased key rates (also see Corollary~\ref{cor:asymptotic_rate}). Crucially, this allows us to keep the $\eta \approx 68.5\%$ detection threshold (even if the key rates are quite poor).

We begin by phrasing the RPS DI-QKD protocol in terms of the generic DI-QKD protocol in Section~\ref{sec:protocol}. For this we introduce two new parameters. First, we denote by $\gamma \in (0, 1)$ the probability of a test round. Second, we denote by $p$ the probability with which each party keeps an outcome $1$ (i.e., Alice (Bob) discards outcomes with $A = 1$ ($B = 1$) with probability $1 - p$). The RPS DI-QKD protocol is then given by choosing the following parameters.

\begin{longtable}{rcp{14cm}}
    $\cM_{i,j}$ & : &
    The channel which
    \begin{enumerate}
        \item Picks $X \in \{0, 1\}$ uniformly at random.
        \item Provides the measurement setting $X$ to Alice's device and records the outcome $A \in \{0, 1\}$.
        \item If $A = 1$, then it picks $P^{A} \in \{\cmark, \xmark\}$ with $\Pr[P^{A} = \cmark] = p$. If $A = 0$, then it always picks $P^{A} = \cmark$.
        \item Picks $T \in \{0, 1\}$ with $\Pr[T = 1] = \gamma$.
        \item Outputs $U = (X, A, P^{A}, T)$.
    \end{enumerate}
    \\
    
    $\cN_{i,j}$ & : &
    The channel which
    \begin{enumerate}
        \item Picks $Y \in \{0, 1, 2\}$ uniformly at random.
        \item Provides the measurement setting $Y$ to Bob's device and records the outcome $B \in \{0, 1\}$.
        \item If $B = 1$, then it picks $P^{B} \in \{\cmark, \xmark\}$ with $\Pr[P^{B} = \cmark] = p$. If $B = 0$, then it always picks $P^{B} = \cmark$.
        \item Outputs $V = (Y, B, P^{B})$.
    \end{enumerate}
    \\
    
    $\textsc{pd}$ & : &
    Defined as 
    \begin{equation*}
        \textsc{pd}(U, V) = \begin{cases}
            (X, Y, A, B, T) & \text{if $T = 1$} \\
            (X, Y, P^{A}, P^{B}, T) & \text{otherwise} \\
        \end{cases}
    \end{equation*}
    \\

    $ \textsc{rk}^A $ & : &
    Defined as
    \begin{equation*}
        \textsc{rk}^A(U, I) = \begin{cases}
            A & \text{if $(X, Y) = (0, 2)$ and $T = 0$ and $P^{A} = P^{B} = \cmark$} \\
            \varnothing & \text{otherwise} \\
        \end{cases}
    \end{equation*}
    \\

    $ \textsc{rk}^B$ & : &
    Defined as
    \begin{equation*}
        \textsc{rk}^B(V, I) = \begin{cases}
            B & \text{if $(X, Y) = (0, 2)$ and $T = 0$ and $P^{A} = P^{B} = \cmark$} \\
            \varnothing & \text{otherwise} \\
        \end{cases}
    \end{equation*}
    \\

    $\textsc{ev}$ & : &
    Defined as
    \begin{equation*}
        \textsc{ev}(K, I) = \begin{cases}
            (X, Y, A, B) & \text{if $T = 1$} \\
            \varnothing & \text{otherwise} \\
        \end{cases}
    \end{equation*}
\end{longtable}
\addtocounter{table}{-1} 
Then, according to Corollary~\ref{cor:asymptotic_rate}, the RPS DI-QKD protocol has asymptotic key rate $r_{\infty} = \Omega((r_{\infty}^{\mathrm{iid}})^2)$. In \cite{Xu_2022} it was shown that $r_{\infty}^{\mathrm{iid}} > 0$ for all $\eta \gtrsim 68.5\%$ and hence this is also true for $r_{\infty}$.

\section{Outlook} \label{sec:outlook}
In this paper we have introduced a method for proving the security of generic DI-QKD protocols. Crucially, by using an additional sampling step, we can prove security even when no Markov-chain or non-signalling conditions are satisfied. Applying these techniques to DI-QKD with random post-selection we get a DI-QKD protocol which can tolerate local detection efficiencies as low as $\eta \approx 68.5\%$. The price for this is a quadratic penalty to the asymptotic key rate. 
More broadly, our methods significantly expand the class of cryptographic protocols for which security can be shown. We hope that this will free future researchers to investigate a broader class of protocols.

From a technical viewpoint, the proof of the sampling statement in Theorem~\ref{thm:renyi_sampling} shows the power of multi-index Schatten norms. The proof makes extensive use of the properties of these norms and it is unclear how one would prove the theorem using only standard Rényi entropies (despite considerable effort we were unable to do so). A feature which makes the multi-index norms particularly useful is the ability to reorder the indices. This seems to provide the missing substitute for the Rényi conditional mutual information.

We conclude with a few open problems and research directions:
\begin{enumerate}
    \item Can the quadratic loss in Corollary~\ref{cor:asymptotic_rate} be improved? While some loss seems unavoidable, it may be possible to perform the sampling in a more sophisticated way to get a better tradeoff between entropy production and leakage. Relatedly, can the $\log |\cB|$ term in Theorem~\ref{thm:renyi_sampling} be replaced by something smaller (like the mutual information that quantifies leakage in~\cite{Arqand_2024B})?
    
    \item What detection efficiency thresholds are reachable in practice? Corollary~\ref{cor:asymptotic_rate} only gives an asymptotic statement and finite-size corrections will quickly give a vanishing key rate.

    \item What detection efficiency $\eta$ is required for DI-QKD? Our results show that $\eta \gtrsim 68.5\%$ suffices. On the other hand, it is known that in the standard Bell scenario of the RPS DI-QKD protocol (two measurement settings with binary outcomes for Alice and three for Bob) no key can be generated if $\eta < \frac{2}{3}$ \cite{Eberhard_1993,Massar_2003,Pironio_2014}. This leaves the interval $(\frac{2}{3}, 68.5\%)$ open. We also remark that there are Bell tests with threshold efficiencies below $\frac{2}{3}$ \cite{Vertesi_2010}; however, these require higher-dimensional entangled states which are challenging to produce experimentally.
    
    \item Is the sampled EAT (Theorem~\ref{thm:sampling_eat}) useful beyond standard DI-QKD? For example, in parallel DI-QKD \cite{Jain_2020,Vidick_2017,Marwah_2025} one encounters a similar issue that the devices' outputs can become correlated with all the measurement settings. In \cite{Marwah_2025} a security proof for parallel DI-QKD was given based on the unstructured EAT from \cite{Marwah_2025B}. Maybe Theorem~\ref{thm:sampling_eat} can be used to avoid the vanishing key rate in \cite{Marwah_2025} which resulted from inherent limitations of the unstructured EAT.\footnote{The key rate proven in~\cite{Marwah_2025} scales as $\varepsilon^{192}$ with the security parameter~$\varepsilon$, up to logarithmic factors, and hence vanishes as $\varepsilon \to 0$.}
    
    \item Is advantage distillation~\cite{Tan_2020,Hahn_2022,Stasiuk_2025} secure against general attacks (see~\cite{Zhang_2023} for a claim in this direction)? Our results may be used to reduce this question to bounding the entropy of a single distillation block without assuming that the device uses within it are iid. The idea would be that such a block can be treated as a single round of the generic protocol of Section~\ref{sec:protocol}. Then, according to Theorem~\ref{thm:DI-QKD_security}, one merely requires a min-tradeoff function for this round. 
\end{enumerate}

\paragraph{Acknowledgements.}
We thank Ashutosh Marwah for useful discussions. This work is part of the project \emph{Certified Randomness Generation} (No.~20QU-1\_225171) of the Swiss State Secretariat for Education, Research and Innovation (SERI). We also acknowledge support from the Swiss National Science Foundation via projects No.~2000-1E\_239000 and No.~20CH21\_218782, the National Centre of Competence in Research \emph{SwissMAP}, and the ETH Zurich Quantum Center. 

\paragraph{(Non-)author contributions.} The project started three years ago after the 2023 Benasque workshop on quantum information. RR proposed the idea of sampling the raw output bits to mitigate the attack from \cite{Sandfuchs_2023}. MS and RR developed a proof of the sampling statement with classical side information. MS and RR were unsuccessful in generalizing the proof to quantum side information. The proof of the fully quantum sampling statement in Theorem~\ref{thm:renyi_sampling} was found by ChatGPT 6.2 Astra. MS wrote the manuscript with input and revisions from RR. ChatGPT and Claude Fable 5.2 were used for proofreading and literature search.

\bibliographystyle{alpha}
\bibliography{sources}

\clearpage
\appendix

\section{Summary of notation} \label{sec:notation}
\renewcommand{\arraystretch}{1.4}
\begin{table}[h!]
    \centering
    \begin{tabular}{|c||p{13cm}|}
        \hline
        \textbf{Notation} & \textbf{Description} \\
        \hline
        \hline
        $\log$ & The logarithm to the base $2$ \\ \hline
        $[n]$ & The set $\{1, \ldots, n\}$ \\ \hline
        $\cD(A)$ & The set of density operators on the system $A$ \\ \hline
        $|A|$ & The dimension of the system $A$ (all systems are finite-dimensional) \\ \hline
        $A^n$ & The systems $A_1 \cdots A_n$ \\ \hline
        $A_{i}^n$ & The systems $A_i \cdots A_n$ \\ \hline
        $\mathrm{Pr}[\Omega]$ & Probability of an event $\Omega\subseteq \mathcal{X}$: $\mathrm{Pr}[\Omega]=\sum_{x \in \Omega} P_X(x)$ \\ \hline
        $\rho_{XA|\Omega}$ & State conditioned on $\Omega \subseteq \mathcal{X}$: $\rho_{XA|\Omega}=\frac{1}{\mathrm{Pr}[\Omega]} \sum_{x \in \Omega} P_X(x) \ketbra{x}_X \otimes \rho_{A|x}$ (Note that $\rho_{XA|\Omega}$ is only well-defined if $\mathrm{Pr}[\Omega] > 0$. This is unproblematic if $\rho_{XA|\Omega}$ is accompanied by a compensating factor of $\mathrm{Pr}[\Omega]$.) \\ \hline
        $\rho_{XA \land \Omega}$ & Subnormalized conditional state given by $\rho_{XA \land \Omega} = \mathrm{Pr}[\Omega]\,\rho_{XA | \Omega}$ \\ \hline
        $\mathcal{I}_{R}$ & Identity channel on the system $R$ \\ \hline
        $\mathbb{P}_{\cC}$ & Set of probability distributions over the alphabet $\cC$ \\ \hline
        $\norm{S}_1$ & The Schatten $1$-norm of $S$, given by $\norm{S}_1 = \tr |S|$ \\ \hline
    \end{tabular}
\caption{Summary of notation used throughout the paper.}
\end{table}

\section{A continuity bound for conditional R\'enyi entropy}\label{app:renyi_continuity}

\begin{appendixLemma}[Exponential moment bound]\label{lem:exponential_moment}
Let $X$ be a real random variable with $\mathbb{E}[\cosh X]\le K<\infty$ and put $\hat X=X-\mathbb{E}[X]$.
Then for every $|\lambda|\le 1$,
\[
    \ln\mathbb{E}[e^{\lambda\hat X}]
    \le \lambda^2\ln^2(2K).
\]
\end{appendixLemma}
\begin{proof}
By Jensen's inequality and the arithmetic--geometric mean inequality,
\[
    \mathbb{E}[e^{\lambda\hat X}]
    \le \mathbb{E}[e^{\lambda X}]\,\mathbb{E}[e^{-\lambda X}]
    \le \bigl(\mathbb{E}[\cosh(\lambda X)]\bigr)^2.
\]
By symmetry we may assume $0\le\lambda\le1$.
The function $f_\lambda(\cosh x)=\cosh(\lambda x)$ is nondecreasing and concave on $[1,\infty)$.
Indeed, for $x>0$, $f_\lambda'(\cosh x)=\lambda\sinh(\lambda x)/\sinh x$ is nonincreasing in $x$
because $\tanh(\lambda x)\ge\lambda\tanh x$ by concavity of $\tanh$ on $[0,\infty)$.
Since $K\le\cosh(\ln(2K))$, Jensen's inequality and $\cosh x\le e^{x^2/2}$ give
\[
    \mathbb{E}[\cosh(\lambda X)]\le f_\lambda(K)
    \le\cosh(\lambda\ln(2K))
    \le \exp\bigl(\tfrac12\lambda^2\ln^2(2K)\bigr). \qedhere
\]
\end{proof}

The following lemma is essentially \cite[Lemma~B.9]{Dupuis_2020} (see also \cite[Lemma 8]{Tomamichel_2009}) except that it is slightly tighter and valid for all $\alpha > 1$.
\begin{appendixLemma}\label{lem:renyi_continuity}
For every state $\rho_{AB}$ and every $\alpha>1$,
\[
    H_{\alpha}(A|B)_{\rho} \geq H(A|B)_\rho-(\alpha-1)\ln(2)\log^2(2|A|).
\]
\end{appendixLemma}
\begin{proof}
Write $\rho=\rho_{AB}$ and $\sigma=\1_A\otimes\rho_B$, restricting $B$ to the support of $\rho_B$.
By pinching, $\rho\le |A|\cP_A[\rho]\le |A|\sigma$. Thus $D_\alpha(\rho,\sigma)\le D_{\max}(\rho,\sigma)\le\log|A|$~\cite{Lennert_2013}.

Suppose $1 < \alpha \leq 2$. Write $\rho = \sum_i p_i\ketbra{u_i}$ and $\sigma=\sum_j q_j\ketbra{v_j}$ in orthonormal eigenbases. Draw $(i,j)$ with probability $p_i|\langle u_i|v_j\rangle|^2$ and set $X=\ln(p_i/q_j)$ on pairs of positive probability. Direct expansion gives
\[
    \mathbb{E}[X]=-(\ln 2)H(A|B)_\rho,\qquad
    \mathbb{E}[e^{(\alpha-1)X}]=\tr[\rho^\alpha\sigma^{1-\alpha}]
    =2^{(\alpha-1)\bar D_\alpha(\rho,\sigma)},
\]
where $\bar D_\alpha$ denotes the Petz R\'enyi divergence. Moreover,
\[
    \mathbb{E}[e^X]=\tr[\rho^2\sigma^{-1}]\le |A|,\qquad
    \mathbb{E}[e^{-X}]=\tr[\Pi_\rho\sigma]\le\tr\sigma=|A|,
\]
since $\|\rho^{1/2}\sigma^{-1}\rho^{1/2}\|_\infty
=\|\sigma^{-1/2}\rho\sigma^{-1/2}\|_\infty\le |A|$ and $\Pi_\rho$ projects onto the support of $\rho$.

Thus $\mathbb{E}[\cosh X]\le |A|$. With $\hat X=X-\mathbb{E}[X]$, the comparison
$D_\alpha\le\bar D_\alpha$~\cite{Lennert_2013} and Lemma~\ref{lem:exponential_moment} with $\lambda=\alpha-1$ give
\[
    H(A|B)_{\rho} - H_{\alpha}(A|B)_{\rho} \leq \frac{1}{\alpha-1}\log\mathbb{E}[e^{(\alpha-1)\hat X}]
    \le (\alpha-1)\ln(2)\log^2(2|A|).
\]
For $\alpha>2$ the same bound follows from $H(A|B)_{\rho} - H_{\alpha}(A|B)_{\rho} \leq 2 \log|A| \leq \tfrac{1}{2} \log^2(2|A|)$ and $\ln 2 > 1/2$.
\end{proof}

\end{document}